%% file: romanxyz1.tex
\documentclass[twocolumn, tighten, twocolappendix]{aastex7}

\usepackage{amsmath}
\usepackage{xcolor}

\newif\ifsimdraft
\simdraftfalse

\input{numbers.tex}

\newcommand{\romanxyz}{RomanXYZ}
\newcommand{\um}{\,\mu{\rm m}}
\newcommand{\Ha}{H$\alpha$}
\newcommand{\Hb}{H$\beta$}
\newcommand{\Lya}{Ly$\alpha$}
\newcommand{\OIII}{[O\,\textsc{iii}]}
\newcommand{\OII}{[O\,\textsc{ii}]}
\newcommand{\NII}{[N\,\textsc{ii}]}
\newcommand{\SII}{[S\,\textsc{ii}]}
\newcommand{\SIII}{[S\,\textsc{iii}]}

\newcommand{\ergcms}{erg~s$^{-1}$~cm$^{-2}$}

\shorttitle{\romanxyz\ I. Galaxies and the Cosmic Web at Cosmic Noon}
\shortauthors{Zhu et al.}

\begin{document}

\title{\romanxyz\ I. Galaxies and the Cosmic Web at Cosmic Noon from Roman Commissioning Grism Spectroscopy}

\author[0000-0003-3307-7525]{Yongda Zhu}
\affiliation{Steward Observatory, University of Arizona, 933 North Cherry Avenue, Tucson, AZ 85721, USA}
\email[show]{yongdaz@arizona.edu}

\author[0000-0002-5367-8021]{Minghao Yue}
\affiliation{Steward Observatory, University of Arizona, 933 North Cherry Avenue, Tucson, AZ 85721, USA}
\email{yuemh@arizona.edu}

\author[0000-0003-4651-8510]{Jiani Ding}
\affiliation{Steward Observatory, University of Arizona, 933 North Cherry Avenue, Tucson, AZ 85721, USA}
\email{jianiding@arizona.edu}

\author[0000-0003-3310-0131]{Xiaohui Fan}
\affiliation{Steward Observatory, University of Arizona, 933 North Cherry Avenue, Tucson, AZ 85721, USA}
\email{xfan@arizona.edu}

\author[0000-0003-1344-9475]{Eiichi Egami}
\affiliation{Steward Observatory, University of Arizona, 933 North Cherry Avenue, Tucson, AZ 85721, USA}
\email{egami@arizona.edu}

\author[0000-0002-1894-3301]{Tim Eifler}
\affiliation{Steward Observatory, University of Arizona, 933 North Cherry Avenue, Tucson, AZ 85721, USA}
\email{timeifler@arizona.edu}

\author[0009-0008-1839-2969]{Fabian Hervas-Peters}
\affiliation{Steward Observatory, University of Arizona, 933 North Cherry Avenue, Tucson, AZ 85721, USA}
\email{fhervaspeters@arizona.edu}

\author[0000-0001-8356-2014]{Elisabeth Krause}
\affiliation{Steward Observatory, University of Arizona, 933 North Cherry Avenue, Tucson, AZ 85721, USA}
\affiliation{Department of Physics, University of Arizona, 1118 East Fourth Street, Tucson, AZ 85721, USA}
\email{krausee@arizona.edu}

\author[0000-0001-9262-9997]{Christopher N. A. Willmer}
\affiliation{Steward Observatory, University of Arizona, 933 North Cherry Avenue, Tucson, AZ 85721, USA}
\email{cnaw@as.arizona.edu}

\author[0000-0001-5211-1958]{Laura C. Keating}
\affiliation{Institute for Astronomy, University of Edinburgh, Royal Observatory, Edinburgh, EH9 3HJ, UK}
\email{laura.keating@ed.ac.uk}

\author[0009-0003-7532-3197]{Arshia Akhtarkavan}
\affiliation{Steward Observatory, University of Arizona, 933 North Cherry Avenue, Tucson, AZ 85721, USA}
\email{aakhtarkavan@arizona.edu}

\author[0000-0003-2344-263X]{George D. Becker}
\affiliation{Department of Physics and Astronomy, University of California, Riverside, CA 92521, USA}
\email{george.becker@ucr.edu}

\author[0000-0002-8651-9879]{Andrew J. Bunker}
\affiliation{Department of Physics, University of Oxford, Denys Wilkinson Building, Keble Road, Oxford, OX1 3RH, UK}
\email{andy.bunker@physics.ox.ac.uk}

\author[0000-0002-6184-9097]{Jaclyn B. Champagne}
\affiliation{Space Telescope Science Institute, 3700 San Martin Drive, Baltimore, MD 21218, USA}
\email{jchampagne@stsci.edu}

\author[0000-0002-4982-0208]{Yu-Hsiu Huang}
\affiliation{Steward Observatory, University of Arizona, 933 North Cherry Avenue, Tucson, AZ 85721, USA}
\email{yhhuang@arizona.edu}

\author[0000-0001-7673-2257]{Zhiyuan Ji}
\affiliation{Steward Observatory, University of Arizona, 933 North Cherry Avenue, Tucson, AZ 85721, USA}
\email{zhiyuanji@arizona.edu}

\author[0000-0002-5768-738X]{Xiangyu Jin}
\affiliation{Department of Astronomy, University of Michigan, 1085 South University Avenue, Ann Arbor, MI 48109, USA}
\email{jxiangyu@umich.edu}

\author[0000-0002-2725-302X]{Yongming Liang}
\affiliation{National Astronomical Observatory of Japan, 2-21-1 Osawa, Mitaka, Tokyo 181-8588, Japan}
\affiliation{Institute for Cosmic Ray Research, The University of Tokyo, 5-1-5 Kashiwanoha, Kashiwa, Chiba 277-8582, Japan}
\email{yongming.liang@nao.ac.jp}

\author[0000-0001-6052-4234]{Xiaojing Lin}
\affiliation{Department of Astronomy, School of Science, Westlake University, Hangzhou, Zhejiang 310030, P. R. China}
\email{xiaojinglin.astro@gmail.com}

\author[0000-0003-4247-0169]{Yichen Liu}
\affiliation{Steward Observatory, University of Arizona, 933 North Cherry Avenue, Tucson, AZ 85721, USA}
\email{yichenliu@arizona.edu}

\author[0000-0002-6221-1829]{Jianwei Lyu}
\affiliation{School of Astronomy and Space Science, Nanjing University, Nanjing 210093, People's Republic of China}
\affiliation{Key Laboratory of Modern Astronomy and Astrophysics, Nanjing University, Ministry of Education, Nanjing 210093, People's Republic of China}
\email{jianwei@nju.edu.cn}

\author[0009-0003-5402-4809]{Zheng Ma}
\affiliation{Steward Observatory, University of Arizona, 933 North Cherry Avenue, Tucson, AZ 85721, USA}
\email{mazh@arizona.edu}

\author[0009-0002-7190-9775]{Emily Macbeth}
\affiliation{Steward Observatory, University of Arizona, 933 North Cherry Avenue, Tucson, AZ 85721, USA}
\email{macbeth@arizona.edu}

\author[0000-0002-9226-5350]{Sangeeta Malhotra}
\affiliation{Astrophysics Science Division, Goddard Space Flight Center, Greenbelt, MD 20771, USA}
\email{sangeeta.malhotra@nasa.gov}

\author[0009-0006-2158-9784]{Katherine Panebianco}
\affiliation{Steward Observatory, University of Arizona, 933 North Cherry Avenue, Tucson, AZ 85721, USA}
\email{kpanebianco@arizona.edu}

\author[0000-0003-4924-5941]{Maria Pudoka}
\affiliation{Steward Observatory, University of Arizona, 933 North Cherry Avenue, Tucson, AZ 85721, USA}
\email{pudoka@arizona.edu}

\author[0000-0001-8630-2031]{D\'avid Pusk\'as}
\affiliation{Steward Observatory, University of Arizona, 933 North Cherry Avenue, Tucson, AZ 85721, USA}
\email{dpuskas@arizona.edu}

\author[0000-0002-1501-454X]{James E. Rhoads}
\affiliation{Astrophysics Science Division, Goddard Space Flight Center, Greenbelt, MD 20771, USA}
\email{james.e.rhoads@nasa.gov}

\author[0000-0002-5104-8245]{Pierluigi Rinaldi}
\affiliation{Department of Astronomy, The University of Texas at Austin, Austin, TX 78712, USA}
\affiliation{Cosmic Frontier Center, The University of Texas at Austin, Austin, TX 78712, USA}
\email{prinaldi@utexas.edu}

\author[0009-0000-5273-7870]{Tristen Shields}
\affiliation{Department of Astronomy, Yale University, 219 Prospect Street, New Haven, CT 06520, USA}
\affiliation{Steward Observatory, University of Arizona, 933 North Cherry Avenue, Tucson, AZ 85721, USA}
\email{tristen.shields@yale.edu}

\author[0000-0002-4622-6617]{Fengwu Sun}
\affiliation{Department of Astronomy, School of Science, Westlake University, Hangzhou, Zhejiang 310030, P. R. China}
\email{sunfengwu@westlake.edu.cn}

\author[0000-0001-6561-9443]{Yang Sun}
\affiliation{Steward Observatory, University of Arizona, 933 North Cherry Avenue, Tucson, AZ 85721, USA}
\email{sunyang@arizona.edu}

\author[0000-0003-0747-1780]{Wei Leong Tee}
\affiliation{Department of Astronomy and Astrophysics, The Pennsylvania State University, 525 Davey Lab, University Park, PA 16802, USA}
\email{wmt5159@psu.edu}

\author[0000-0002-7633-431X]{Feige Wang}
\affiliation{Department of Astronomy, University of Michigan, 1085 South University Avenue, Ann Arbor, MI 48109, USA}
\email{fgwang@umich.edu}

\author[0000-0003-0871-8941]{Jiachuan Xu}
\affiliation{Department of Physics, Northeastern University, Boston, MA, 02115, USA}
\email{jiac.xu@northeastern.edu}

\author[0000-0001-5287-4242]{Jinyi Yang}
\affiliation{Department of Astronomy, University of Michigan, 1085 South University Avenue, Ann Arbor, MI 48109, USA}
\email{jyyangas@umich.edu}

\author[0000-0002-1574-2045]{Junyu Zhang}
\affiliation{Steward Observatory, University of Arizona, 933 North Cherry Avenue, Tucson, AZ 85721, USA}
\email{junyuzhang@arizona.edu}

\begin{abstract}
We present a first look at galaxies and the cosmic web from grism observations of \fieldJName, a \areaDeg~deg$^{2}$ commissioning field of the Nancy Grace Roman Space Telescope. With our \romanxyz\ pipeline, we measure robust emission-line redshifts for \nSample\ galaxies and active galactic nuclei at $\zLo<z<\zHi$ and release photometric and emission-line catalogs. In the deep area, the median formal $5\sigma$ \Ha\ line-flux limit is $\lineLimFiveSigMain\times10^{-17}$~\ergcms. Among matched robust emitters with \Ha\ or \OIII\ in the grism band, \zaccFrac\ of the redshifts agree with NIRSpec or DESI. The three-dimensional map reveals sheet-like walls of galaxies that span the field, along with candidate overdensities. We trace these structures with two galaxy samples, one selected by emission lines, with precise grism redshifts, and one selected by broadband photometry. The apparent relation between star formation and environment depends on the choice of tracer and on the scale over which we measure density. By repeating the density measurements in smaller fields, we find that identifying the galaxies in the densest environments requires a wide field, particularly when density is measured on scales of several comoving Mpc. Roman's precise redshifts and wide, contiguous coverage will allow surveys over more than 2,000~deg$^{2}$ to test these effects across many independent cosmic environments.
\end{abstract}


\section{Introduction} \label{sec:intro}

\begin{figure*}[!t]
    \centering
    \includegraphics[width=\textwidth]{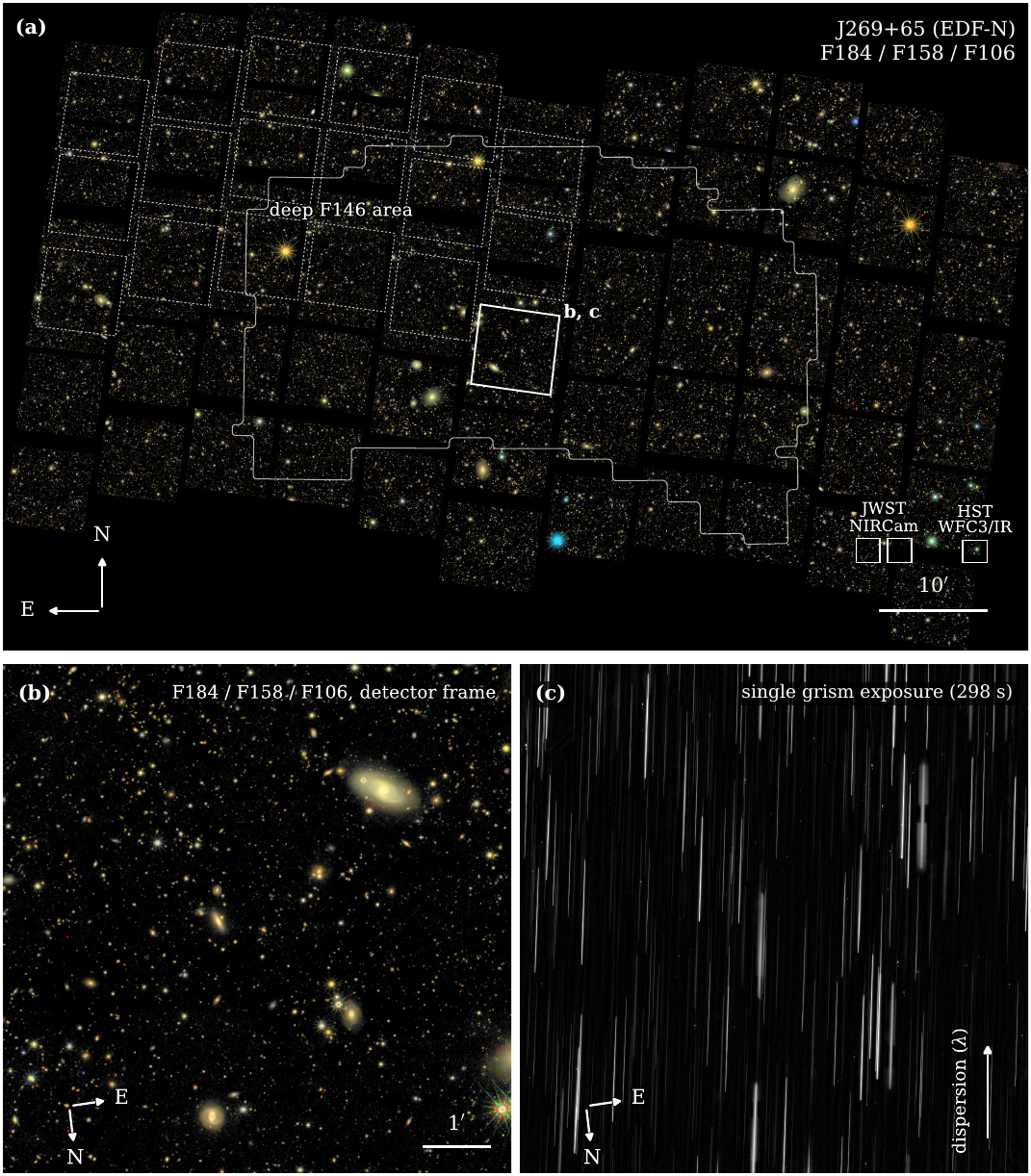}
    \caption{
    The \fieldJName\ field (EDF-N). \textbf{(a)}: Color composite at 1.3\arcsec\ pixels (block-averaged from the native $0\farcs11$ pixels). The dark gaps separate the 18 sensor chip assemblies (SCAs) of the WFI in the single F106, F158 and F184 exposures, and the white contour marks the deep F146 area. The dashed outlines show the 18 SCAs of one grism exposure, taken at a different pointing from the direct images, and the solid square marks its detector SCA\rgbScaNum, shown in (b) and (c). The HST WFC3/IR and JWST NIRCam fields are drawn to scale, and the bar is \rgbScaleArcmin$'$. \textbf{(b)}: The F184/F158/F106 colors resampled onto the native $0\farcs11$ pixel grid of SCA\rgbScaNum\ in that \rgbScaExp~s grism exposure. \textbf{(c)}: The grism exposure itself, dispersed along the detector columns.
    }
    \label{fig:rgb}
\end{figure*}

Spectroscopic redshift surveys turn images of the sky into three-dimensional maps. At low redshift, the Sloan Digital Sky Survey (SDSS) \citep{york_sloan_2000} and the Dark Energy Spectroscopic Instrument (DESI; \citealt{desi_collaboration_desi_2016,desi_collaboration_data_2026}) have measured redshifts of millions of galaxies and quasars. These redshifts support studies that range from galaxies and active galactic nuclei (AGN) to cosmology. Slitless spectroscopy offers a complementary approach, because it obtains a spectrum of every source in the field without preselecting targets. Slitless surveys with the Hubble Space Telescope (HST), such as 3D-HST and the WFC3 Infrared Spectroscopic Parallel (WISP) survey \citep{atek_wfc3_2010}, have built emission-line catalogs, line counts and resolved \Ha\ maps \citep[e.g.,][]{brammer_3d-hst_2012,momcheva_3d-hst_2016,nelson_spatially_2016,bagley_hst_2020,matharu_clear_2022}, and JWST slitless surveys have extended this work to $z\sim4$--9, where they also reveal galaxy overdensities \citep[e.g.,][]{oesch_jwst_2023,sun_first_2023,helton_identification_2024,danhaive_dawn_2025,lin_luminosity_2026,sun_slitless_2025,fudamoto_sapphires_2026}. At high redshift, JWST spectroscopic surveys such as the JWST Advanced Deep Extragalactic Survey (JADES; \citealt{eisenstein_overview_2026,bunker_jades_2024,deugenio_jades_2025}) also measure the emission lines of thousands of faint galaxies. Their fields, however, are small: a single pointing covers a few to about ten arcmin$^{2}$ (Figure~\ref{fig:rgb}), and the largest grism surveys reach about 600~arcmin$^{2}$ in contiguous fields \citep{brammer_3d-hst_2012} and about 2,200~arcmin$^{2}$ in pure-parallel fields with HST \citep{battisti_wfc3_2024} and a few hundred arcmin$^{2}$ with JWST \citep[e.g.,][]{oesch_jwst_2023,shen_nexus_2024}.

The Nancy Grace Roman Space Telescope brings slitless spectroscopy to wide fields \citep{spergel_wide-field_2015,akeson_wide_2019,wang_high_2022}. Its Wide Field Instrument (WFI) covers 0.28~deg$^{2}$ per pointing, and the G150 grism spans $0.97$--$1.92\um$ \citep{bray_spectral_2024}. This band places \Ha\ at $0.5<z<1.9$, \OIII\ at $0.9<z<2.8$ and \OII\ at $1.6<z<4.2$. It thus covers cosmic noon, $1\lesssim z\lesssim3$, when the cosmic star formation rate peaked \citep{madau_cosmic_2014} while galaxies were still being assembled within the large-scale structures in which they were embedded. Rest-frame optical emission lines trace how these galaxies formed stars and provide measurements of the physical conditions of their gas. The redshift of each line also places its galaxy in the three-dimensional large-scale structure. The High Latitude Wide Area Survey (HLWAS) will obtain G150 spectra over more than 2,000~deg$^{2}$ in its Medium tier and about 19~deg$^{2}$ in its Deep tier, which reaches line fluxes of a few $10^{-17}$~\ergcms\ \citep{observations_time_allocation_committee_roman_2025,the_hlis_project_infrastructure_team_high-latitude_2026}. Roman will thus map galaxies and their large-scale structure at cosmic noon over far larger volumes than before. The Euclid first quick data release (Q1) and first data release (DR1) also include slitless spectra of the field studied here \citep{euclid_collaboration_euclid_2026-1,euclid_collaboration_euclid_2026-2,euclid_collaboration_euclid_2026-5}.

\begin{figure*}[!t]
    \centering
    \includegraphics[width=\textwidth]{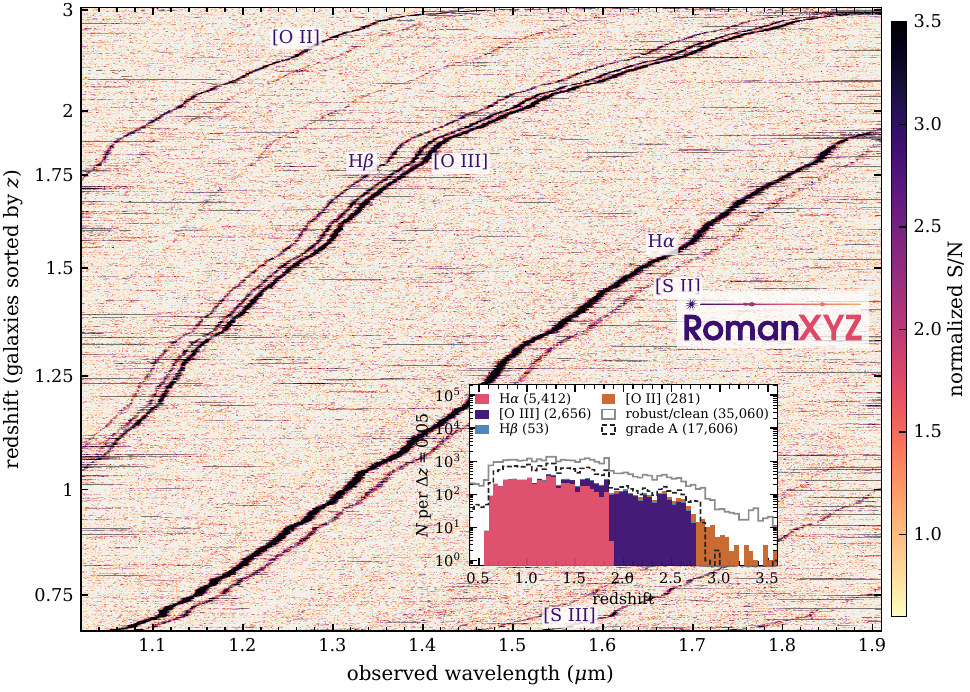}
    \caption{
    Line spectra of the \nSample\ robust emitters, sorted by redshift ($z_{\rm best}$). Each row averages the continuum-filtered S/N per 10~\AA\ of adjacent galaxies in redshift order. The color is the normalized S/N: in each wavelength column, the S/N minus its median across galaxies, divided by its robust scatter, both measured from pixels without strong lines. Dotted curves mark the tracks of \OII, \Hb, \OIII, \Ha, \SII\ and \SIII. The continuum filter leaves negative residuals on either side of strong lines. Inset: redshift distribution of the robust emitters by anchor line. The grey outline adds the clean candidates that are not robust (a robust emitter need not be clean, Section~\ref{sec:selection_cuts}). The numbers count the galaxies within the plotted redshift range.
    }
    \label{fig:stack}
\end{figure*}

The commissioning observations of the WFI give a first preview of this survey science. In this paper, we analyze \fieldJName, a representative commissioning field in the Euclid Deep Field North (EDF-N), near the north ecliptic pole. The observations contain \tGrismTotalHr~hr of grism exposures over about 1~deg$^{2}$ and overlap with public spectroscopy from DESI and the JWST Near Infrared Spectrograph (NIRSpec). We extract the spectra from the mission-calibrated level-2 (L2) count-rate images with \romanxyz, which extends the NIRCam wide-field slitless spectroscopy (WFSS) reduction of our previous studies \citep{zhu_quasar_2025,zhu_galaxy_2026}, itself based on a modified version of the public \texttt{nircam\_grism} code \citep{sun_first_2023,sun_slitless_2025}. We describe the data and the quality of the reduction, measure the redshift accuracy, and release the automated photometric and emission-line catalogs. The \nSample\ robust emission-line galaxies, detected in \Ha, \OIII, \Hb\ and \OII\ across the field (Figure~\ref{fig:stack}), map the cosmic web in three dimensions. Their \Ha\ and \OIII\ number counts at the depths of the HLWAS test the emission-line population models used to forecast the Roman and Euclid redshift surveys \citep{pozzetti_modelling_2016,wang_high_2022,euclid_collaboration_euclid_2025-1}. The sample also shows the range of galaxies that the grism finds, from star-forming galaxies to broad-line AGN, including little red dots (LRDs), and extended galaxies with resolved line emission.

In this paper, we also compare galaxy properties across environments and test how the inferred environments depend on the tracer population and field size. Such comparisons need observations that cover both the overdense regions and the less dense regions around them. At $z\sim1$--2, narrow-band, grism and spectroscopic studies have found that the star formation and dust of galaxies depend on their environment \citep{elbaz_reversal_2007,sobral_dependence_2011,hayashi_properties_2011,koyama_massive_2013,chartab_large-scale_2020,matharu_hstwfc3_2021}, and JWST now extends such comparisons to the ionizing properties of \Ha\ emitters \citep{zhu_smiles_2025} and to protocluster galaxies at $z>6$ \citep{champagne_quasar-anchored_2025,li_reionization_2026}. The trends at cosmic noon differ between studies \citep{darvish_effects_2016,chartab_large-scale_2020,taamoli_large-scale_2024}, and part of the difference may come from how environment is measured. Emission-line redshifts locate galaxies precisely along the line of sight, while multiband photometry includes galaxies with weak or absent emission lines, so the two samples need not assign the same environments to the same galaxies. Field size also matters. Protoclusters at $z\sim2$ extend over 10--30~comoving Mpc, or about 7--20~arcmin \citep{chiang_ancient_2013}, so small fields contain few such structures and little of their surroundings. Within this field, we compare densities from the spectroscopic redshifts of line-selected galaxies and from photometric redshifts, and use Roman's contiguous coverage to ask how well smaller surveys can identify the galaxies in the densest parts of the cosmic web.

This paper is the first of the \romanxyz\ series on these data. Paper~II (Y.~Liu et al., in preparation) will present an LRD found in these data. Companion papers will present the connection between galaxies and the \Lya\ forest (Y.~Zhu et al., in preparation), a high-purity emission-line catalog and metal poor galaxies at cosmic noon (J.~Ding et al., in preparation), broad-line AGN (J.~Zhang et al., in preparation), overdensities (Z.~Ma et al., in preparation), galaxy kinematics and kinematic lensing (F.~Hervas-Peters et al., in preparation), and galaxy-scale strong lenses (M.~Yue et al., in preparation).

This paper is organized as follows. Sections~\ref{sec:obs} and \ref{sec:sample} describe the data, the released catalogs and the redshift accuracy. Sections~\ref{sec:sci_lss}--\ref{sec:ion} show what the catalog contains: the cosmic web as traced by the line emitters, the \Ha\ and \OIII\ number counts that connect this field to the HLWAS forecasts, and the range of galaxies, including the broad-line AGN and resolved line maps that later papers will study in detail. Section~\ref{sec:tracer} compares galaxy properties across environments and tests the effects of the tracer and the field size. Section~\ref{sec:outlook} gives an outlook for the HLWAS, and Section~\ref{sec:summary} summarizes the results. Appendix~\ref{app:reduction} describes the reduction and calibration, and Appendix~\ref{app:density} the selection function, the \Ha-to-UV sample and the photometric redshifts. We use the Planck flat $\Lambda$CDM cosmology, $H_0=67.4$ km s$^{-1}$ Mpc$^{-1}$, $\Omega_{\rm m}=0.315$, and $\Omega_\Lambda=0.685$ \citep{planck_collaboration_planck_2020}. All magnitudes are in the AB system.

\section{Data and Analysis} \label{sec:obs}

\subsection{Observations} \label{sec:obs_obs}

We use the commissioning observations of the \fieldJName\ field, named for the approximate right ascension and declination of its center in degrees. The grism depth of its central area is similar to that of the HLWAS Deep tier (Section~\ref{sec:reduction_summary}), and Section~\ref{sec:imaging} gives the depths of the direct images. Programs \progMain\ and \progSecond\ obtained the grism data between \obsDateFirst\ and \obsDateLast\ (UT), with \tGrismTotalHr~hr of grism exposures and \tImgTotalS~s of direct imaging. The source catalog also uses \tImgExtraKs~ks of imaging from commissioning programs \progImgExtra, obtained between \obsDateFirstAll\ and \obsDateLastAll, which add the F062, F087 and F129 bands and deeper F146, F158 and F184 imaging over parts of the field (Table~\ref{tab:obs}). The field overlaps the JWST NEXUS survey \citep{shen_nexus_2024,zhuang_nexus_2026} and a DESI survey-validation field \citep{desi_collaboration_validation_2024}, which supply the reference spectroscopy used in Section~\ref{sec:zperf}.

The \nExpGrismTotal\ grism exposures cover \areaGrismDeg~deg$^{2}$. The \nExpRollMain\ exposures at the main roll of \rollMain, including all long (\tExpGrism~s) exposures, cover the whole mosaic. The \nExpRollSecond\ short (\tExpGrismShort~s) exposures at \rollSecond\ cover only the central pointing, with a dispersion direction \rollSepDeg$^{\circ}$ from the main roll. A source has up to \nExpPerSourceMax\ exposures (median \nExpPerSourceMedian), almost all at the main roll, so for most purposes the data have a single dispersion direction.

\begin{deluxetable}{lcccccc}
\tablecaption{Grism and imaging exposures of the \fieldJName\ field used in this paper\label{tab:obs}}
\tablehead{
\colhead{Element\rule{18.5pt}{0pt}} & \colhead{\rule{18.5pt}{0pt}Program\rule{18.5pt}{0pt}} & \colhead{\rule{18.5pt}{0pt}Roll\rule{18.5pt}{0pt}} & \colhead{\rule{18.5pt}{0pt}$t_{\rm exp}$\rule{18.5pt}{0pt}} & \colhead{\rule{18.5pt}{0pt}Exposures\rule{18.5pt}{0pt}} & \colhead{\rule{18.5pt}{0pt}Frames\rule{18.5pt}{0pt}} & \colhead{\rule{18.5pt}{0pt}Date\rule{18.5pt}{0pt}} \\
\colhead{} & \colhead{} & \colhead{(deg)} & \colhead{(s)} & \colhead{} & \colhead{} & \colhead{}
}
\startdata
\obsTableRows
\enddata
\tablecomments{Filter names give the central wavelength in units of 10~nm (e.g., F158 at $1.58\um$). One row per optical element, dispersion direction (labeled by the median roll angle of the exposures) and exposure time. A frame is one detector of one exposure, the program is the Roman commissioning program, and the date is the UT start date of the exposures. Imaging from programs other than \progMain\ and \progSecond\ (roll ---) was taken at several roll angles and enters only the source catalog and the photometry. Exposure times are rounded to the nearest second, so the totals in Section~\ref{sec:obs_obs} differ slightly from sums over this table.}
\end{deluxetable}

G150 disperses along the detector columns at about \dispersionApx~\AA\ pixel$^{-1}$. For a point source, its resolving power is $R\simeq460\,(\lambda/1\um)$ and its line full width at half maximum (FWHM) is about 22~\AA. The first-order spectrum spans about 1,100 rows, the zeroth order is a compact knot about 1,700 rows away, and the second order, with about \orderTwoRatio\ of the first-order peak sensitivity, extends up to 2,000 rows on the other side. Because the grism images an extended source at each wavelength with its own shape, the spectral resolution and the overlap with neighbors depend on the size of the source and on the roll angle.

We detect sources on a deep stack of all imaging bands, so that the catalog covers the whole grism footprint (Section~\ref{sec:imaging}). The direct catalog contains \nDirectSources\ sources, of which \nRepeatConfirmed\ are confirmed: their signal-to-noise ratio (S/N) on the stack is at least \confirmSnr, and they are significant in more than one band. We extract the \nSpectra\ confirmed sources with a stack S/N~$\geq\directSNRmin$ and at least \minCoverage\ of the first-order trace on a detector.

The field covers \areaDeg~deg$^{2}$, the part of the grism footprint that holds cataloged sources. The deep area, the central pointing imaged in F146 by program \progSecond, covers \areaDeep~deg$^{2}$, and the outer area covers the remaining \areaOuter~deg$^{2}$. The depth differs strongly between the two. In the deep area, a source has a median of \nExpDeepMedian\ grism exposures (\tGrismDeepAreaKs~ks), and in the outer area only \nExpOuterMedian\ (\tGrismOuterAreaKs~ks), so even bright lines can be missed there. We therefore measure the completeness separately in the two areas (Appendix~\ref{sec:selection}) and quote the line-flux depth for the deep area. For the number counts, we weight each area by the fraction of its extracted sources that fall on at least one grism exposure, giving a total of \lfArea~deg$^{2}$ (Section~\ref{sec:sci_lf}).

\subsection{Imaging and photometry} \label{sec:imaging}

The direct images provide the source catalog, the photometry and the positions from which the spectra are extracted. Programs \progMain\ and \progSecond\ cover \areaImgWide~deg$^{2}$ in F106, F158 and F184, mostly with single exposures of \imgTexpFOneZeroSix~s, and the central \areaImgFOneFourSix~deg$^{2}$ in F146 with up to eight exposures. The other programs add F062, F087 and F129 over \covAreaFZeroEightSeven~deg$^{2}$ and deeper F146 and F184 imaging over parts of the field (Table~\ref{tab:obs}). Appendix~\ref{app:coverage} maps the exposure times of the grism and of each band. The \texttt{romancal} \citep{brett_graham_spacetelescoperomancal_2026} L2 images are flat-fielded, flux-calibrated and aligned to Gaia DR3, with a median rms of \astromRmsMas~mas from about \nGaiaMatchMed\ stars per detector. We further mask hot pixels and detector artifacts, remove the correlated read noise of each readout channel, subtract a smooth background with the sources masked, and combine the exposures of each band into a mosaic with \imgPixScale\arcsec\ pixels (details in Appendix~\ref{app:reduction}). We detect the sources with SEP \citep{barbary_sep_2016} on the inverse-variance weighted stack of all bands, at \detThreshSigma$\sigma$ over at least \detMinArea\ pixels, and measure their centroids, shapes and Kron apertures on the stack. The $5\sigma$ point-source depths are \imgDepthFOneZeroSix, \imgDepthFOneFiveEight\ and \imgDepthFOneEightFour~mag in single F106, F158 and F184 exposures and \imgDepthFOneFourSix~mag in the deepest F146 area.

The automated photometric catalog measures forced fluxes in every band on the segmentation of the stack: (1) aperture fluxes within \rApForced\arcsec, corrected to total with the curve of growth of point sources out to \rTotForced\arcsec\ (corrections of \apcorLo--\apcorHi), and (2) total fluxes, the Kron flux multiplied by the same point-source correction evaluated at the Kron radius, which give the magnitudes used throughout this paper. Kron fluxes alone miss the extended wings of the Roman PSF: for point sources they are \kronPointLossLo--\kronPointLossHi~mag fainter than the total fluxes. F146, which spans the grism band, enters the detection stack and normalizes the contamination model, but not the colors. For point sources at $19<m<22$, the total F106, F158 and F184 magnitudes agree with the Euclid $Y_E$, the interpolated $J_E$ and $H_E$, and the $H_E$ magnitudes with median offsets of \eucYOffForced, \eucJHOffForced\ and \eucHOffForced~mag and scatters (NMAD) of \eucYNmadForced, \eucJHNmadForced\ and \eucHNmadForced~mag.

\subsection{Spectral extraction and redshifts} \label{sec:reduction_summary}

We extract spectra and measure redshifts with \romanxyz\ from the mission-calibrated L2 images. This paper uses the \drVersion\ reduction made with \romanxyz\ version \pipeVersion. The input images were processed with \texttt{romancal} version \romancalVersion\ \citep{brett_graham_spacetelescoperomancal_2026} and the reference files of Calibration Reference Data System (CRDS) context \texttt{\crdsContext}. Appendix~\ref{app:reduction} describes the methods. We refit the pre-flight \texttt{roman\_disperser} trace model to isolated field stars and model the dispersed light of every source brighter than $m_{\directFilter}=27$ in orders 0, 1 and 2. Each source is modeled with its own direct-image profile and with the spectrum of the best-fitting template at its photometric redshift. The summed models of the neighbors give the expected contamination of each spectrum and its uncertainty.

For each source, we extract 2-D spectra from individual exposures and coadd them separately for each roll angle (dispersion direction) and over all exposures. We also extract optimal 1-D spectra and propagate their covariances. We remove the continuum with a running median that excludes the emission lines found in the stack of all exposures, search the spectra for emission lines, and identify each line as \Ha, \OIII, \Hb\ or \OII. We do not search for \Lya\ at $z>7$ in this paper. For the science samples, we use $z_{\rm best}$, which combines an emission-line template fit with a photometric redshift and a magnitude--size prior, the mean photometric-redshift distribution of the field galaxies with a similar magnitude and size. We use the NIRSpec redshifts to estimate the reliability of each solution. The DESI galaxies are brighter than most emitters, so we keep them as an independent check. For the \Ha\ counts and line-flux limits, we measure each line in the 2-D spectra of the individual exposures with a model that combines the galaxy's spatial profile in the direct image with a Gaussian spectral profile. The normalization of this model gives the line flux. This is the matched-filter measurement described in Appendix~\ref{sec:fluxcal}. The other line measurements use Gaussian fits to the optimal 1-D spectra, placed on the same flux scale where needed. All grism fluxes are calibrated with the in-flight sensitivity measured from the standard stars of calibration program 1013 (Appendix~\ref{sec:fluxcal}).

Appendix~\ref{app:reduction} gives the calibration tests, and we summarize here the results relevant for our analyses. The fitted trace model has median residuals of \traceMedDxProd\ and \traceMedDyProd~pixels across and along the dispersion, and comparison with NIRSpec and DESI gives a redshift scatter of $\zaccSigma(1+z)$ (Section~\ref{sec:zperf}). Residual contamination near bright neighbors is the main source of spurious lines and incorrect line identifications. Synthetic F158 photometry from 1-D spectra extracted with this sensitivity gives a median flux ratio of \fluxFlightPointRatio\ (16th--84th percentiles \fluxFlightPointLo--\fluxFlightPointHi) relative to the imaging photometry of point sources. In the deep area, the median \Ha\ emitter, observed for \texpMainKs~ks, has a formal $5\sigma$ line-flux limit of $\lineLimFiveSigMain\times10^{-17}$~\ergcms, below the Deep-tier design limit of $\lineLimDeepHlwas\times10^{-17}$~\ergcms\ for the longer \tGrismDeepKs~ks Deep-tier exposures. Faint lines measured at both roll angles, however, scatter by \pullSecondMain\ times their formal errors, so the formal errors from error propagation may underestimate the uncertainties (Section~\ref{sec:outlook}).

\section{Emission-line Census and Redshifts} \label{sec:sample}

We build the emission-line census with a selection that favors purity over completeness, and validate its redshifts against NIRSpec and DESI.

\subsection{Emission-line sample} \label{sec:selection_cuts}

In the flight data, many emission-line candidates turn out to be residuals of the contamination model or detector artifacts. We therefore test each line again in the 2-D spectra before it enters the sample. Of the \nSpectra\ extracted spectra, \nCand\ have at least one emission line with S/N $\geq5$ in the continuum-filtered optimal spectrum and an accepted line identification (a \emph{line candidate}). Among these candidates, \nClean\ are \emph{clean} (for the definition see Appendix~\ref{sec:lineid}). The robust sample defined below need not be a subset of the clean candidates. The clean flag also requires that every exposure group agree on the strongest line, which fails for most sources observed at two roll angles, so the robust selection uses its own exposure test (item 2). A \emph{robust} emitter has an \emph{anchor line}, the line that sets the source's redshift, with S/N $\geq10$ in the 1-D spectrum and a contamination share (Appendix~\ref{sec:lineid}) $\leq0.2$. We also require that the anchor line:
\begin{enumerate}
    \item sits on the source's trace in the 2-D coadd, with the source's cross-dispersion profile (Appendix~\ref{sec:lineid}).

    \item is seen consistently in the exposures containing the source: the fluxes in the two halves of the exposures agree, and for more than four exposures the per-exposure fluxes have a reduced $\chi^2<3$, so a cosmic ray, hot pixel or a neighbor's line in one exposure is rejected. Each exposure's error includes an extra \expSysFrac\ of the line flux, which matches the excess scatter of line fluxes between exposures (Appendix~\ref{sec:fluxcal}). Without this extra term, bright lines fail the test.
    \item is shaped like a line: it has a FWHM of 15--100~\AA, it is not the zeroth-order image of another source, and it is not located at a sharp edge of the contamination model.
    \item does not come from a star. On a bright star's continuum, a weak pseudo-peak of cool stars at $1.322\um$, between the Al\,\textsc{i} line at $1.313\um$ and the edge of the H$_2$O band, reaches S/N $\sim$10--35 and mimics \Ha\ at $z=1.015$. We remove point-like bright sources (half-light radius $<1.35$~pixels and F146 $<21.5$) and sources whose spectrum matches the median absorption spectrum of the field's bright point sources. We keep point-like sources with a DESI or NIRSpec redshift, a broad line (Section~\ref{sec:agn}) or a line that the stellar spectrum does not explain, such as the compact AGN ID~\exampleBroadID\ (F146~$=\exampleBroadMag$, Section~\ref{sec:ion}). None of the \nStarVeto\ removed emitters has a DESI or NIRSpec redshift.

    \item is \Ha, \OIII, \OII\ or \Hb.
\end{enumerate}
The redshift of a robust emitter is its $z_{\rm best}$ (Appendix~\ref{sec:lineid}). We leave out emitters whose posterior has no mode and those on a string or streak artifact of the direct images. In total, \nSample\ sources pass, and we refer to them as the robust sample. We keep, but flag, lines on stellar halos and ghosts and lines that form a broad band tilted across the 2-D spectrum, the signature of a streak in the grism image. Independently of the robust selection, the $z_{\rm best}$ redshifts of the line candidates are graded by their calibrated probability: \nGradeA\ are grade A and \nGradeB\ grade B (Section~\ref{sec:zperf}).

Table~\ref{tab:samples} summarizes the samples used in this paper. The robust sample contains \nSample\ galaxies at $\zLo<z<\zHi$, with a median redshift of \zMedian\ and a surface density of \surfaceDensity\ per deg$^{2}$ (Figure~\ref{fig:stack}, inset). From $z\simeq0.5$ to $z\simeq4$, at least one strong optical line falls in the G150 band, as the line tracks of Figure~\ref{fig:stack} show. Most redshifts are anchored on \Ha: \nHa\ galaxies at $z=\zRangeHa$. The remaining redshifts are anchored on \OIII\ for \nOIII\ galaxies ($z=\zRangeOIII$), on \OII\ for \nOII\ ($z=\zRangeOII$), and on \Hb\ for \nHb\ ($z=\zRangeHb$). \Ha\ dominates because it is the brightest line of most star-forming galaxies. The line-template fit detects two or more lines in \fracMultiLinePost\ of the sample, and \nOIIIHaPairs\ galaxies have both \OIII\ and \Ha\ detected and verified in the same spectrum.

\begin{table*}[!t]
\centering
\caption{Samples used in this paper}\label{tab:samples}
\footnotesize
\begin{tabular}{llrl}
\hline\hline
Sample & Definition & Number & Sections \\
\hline
Direct catalog & sources detected on the stack of all imaging bands & \nDirectSources & \ref{sec:imaging}, \ref{sec:catalogs} \\
Extracted spectra & confirmed sources with stack S/N~$\geq\directSNRmin$ on the grism footprint & \nSpectra & \ref{sec:selection_cuts} \\
Line candidates & a line with S/N~$\geq5$ and an accepted identification & \nCand & \ref{sec:selection_cuts} \\
Clean candidates & candidates with low contamination, a narrow line and consistent exposures & \nClean & \ref{sec:selection_cuts} \\
Robust emitters & anchor line at S/N~$\geq10$ passing the tests of \ref{sec:selection_cuts} & \nSample & \ref{sec:sample}--\ref{sec:tracer} \\
Grade A / B & $z_{\rm best}$ with calibrated probability $p_{\rm cal}\geq0.8$ / 0.5 & \nGradeA\ / \nGradeB & \ref{sec:zperf}, \ref{sec:sci_lss} \\
All \Ha\ emitters & on-trace \Ha\ candidates with 2-D S/N~$\geq5$ (robust: \lfNHaRob) & \lfNHa & \ref{sec:sci_lf} \\
All \OIII\ emitters & \OIII\ S/N~$\geq5$ at the emitter redshift (robust: \oiiiNRob) & \oiiiNAll & \ref{sec:sci_lf} \\
Kinematic candidates & extended emitters with a usable line at S/N~$\geq\kinSNRMin$ & \nKinematic & \ref{sec:sci_kin} \\
Compact broad-line emitters & compact sources with a broad \Ha\ component & \nCBETierOneAll & \ref{sec:agn} \\
\Ha-to-UV sample & robust \Ha\ emitters with \OIII\ and UV photometry & \xiN & \ref{sec:ion_xi}, \ref{sec:tracer} \\
Photometric tracers & Euclid $H<24$ galaxies with $\sigma_z/(1+z)<0.1$ & \pzNTracer & \ref{sec:tracer} \\
Photometric targets & galaxies at $1<z_{\rm phot}<1.85$ with rest-frame colors & \pzNTarget & \ref{sec:tracer} \\
\hline
\end{tabular}
\par\smallskip
\begin{minipage}{0.95\textwidth}\footnotesize Note---The robust emitters need not be clean candidates (Section~\ref{sec:selection_cuts}). The all-emitter samples are the line candidates used for the number counts, before the purity and completeness corrections.\end{minipage}
\end{table*}

\subsection{Redshift accuracy} \label{sec:zperf}

\begin{figure*}[!t]
    \centering
    \includegraphics[width=\textwidth]{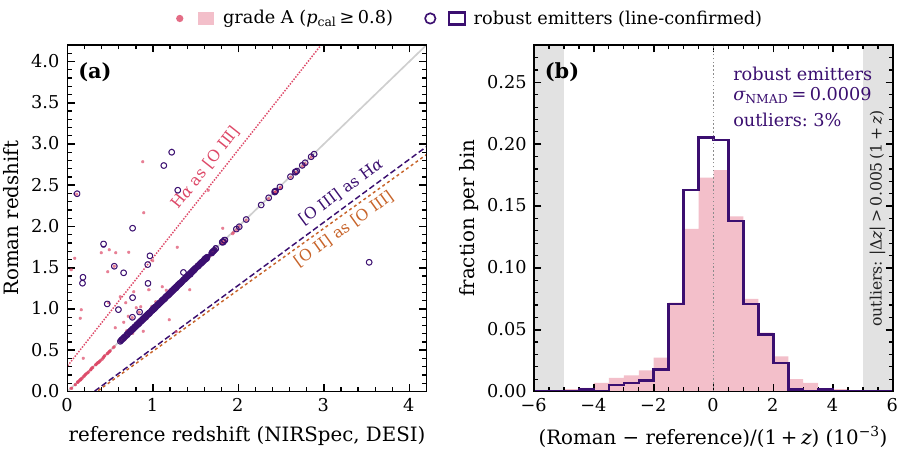}
    \caption{
    Roman redshifts against NIRSpec and DESI. \textbf{(a)}: Robust emitters (purple open circles) and galaxies with a grade-A $z_{\rm best}$ (pink points; $p_{\rm cal}\geq0.8$, Section~\ref{sec:zperf}). Lines mark the main confusion tracks. \textbf{(b)}: $\Delta z/(1+z)$ of the robust emitters and of the \valFigNPEight\ grade-A galaxies. \valFigRobustOut\ robust emitters and \valFigPEightOut\ grade-A galaxies lie outside the plotted range. The outlier fraction of the robust emitters refers to those whose reference redshift places \Ha\ or \OIII\ in the band (Section~\ref{sec:zperf}).
    }
    \label{fig:validation}
\end{figure*}

We assess the redshift accuracy and completeness using reference spectra from NIRSpec and DESI. We match the direct catalog within $0\farcs3$ to \nRefNirspec\ extracted sources with secure NEXUS NIRSpec redshifts \citep{shen_nexus_2024}, \nRefDesi\ DESI DR1 quasars \citep{desi_collaboration_data_2026}, and \nRefDesiGal\ additional galaxies from the DESI DR1 One-Percent Survey with no redshift warning and $\Delta\chi^2>25$ \citep{desi_collaboration_early_2024}. We count a robust or grism redshift as correct when $|\Delta z|/(1+z)<\rvTolNarrow$, and a line-candidate or $z_{\rm best}$ redshift when $|\Delta z|/(1+z)<\zTol$ (Figure~\ref{fig:validation}). The narrower tolerance tests the redshift precision. The wider one tests only the line identification, because an incorrect line identification almost always gives $|\Delta z|/(1+z)>\zTol$. We also use it for the purity model of Appendix~\ref{sec:selection}.

The redshifts of the robust sample, their $z_{\rm best}$ values, are reliable. Of the \rvAllN\ matched emitters, \zaccN\ have a reference redshift that places \Ha\ or \OIII\ at 1.0--$1.9\um$, inside the G150 band. The robust and reference redshifts agree for \zaccOk\ of these emitters within $|\Delta z|/(1+z)<\zaccTol$ (\zaccFrac, with a 68\% interval of \zaccCI). The agreement is similar for NIRSpec and DESI. The remaining reference galaxies have neither of these strong lines in G150. Most of the few disagreements exceed $\rvTolWide(1+z)$, as expected for false or misidentified lines. The outliers above the confusion tracks of Figure~\ref{fig:validation}a are mostly DESI galaxies at $z<0.5$, for which no strong optical line falls in the band. A few of their Roman lines are \SIII, He\,\textsc{i}~$\lambda10830$ or Pa$\beta$ taken as \Ha, and most match no line at the DESI redshift.

We measure the redshift precision from the concordant robust emitters: those whose redshifts agree with the reference values within $\zaccTol(1+z)$, including sources without \Ha\ or \OIII\ in the band. Their normalized redshift differences, $\Delta z/(1+z)$, show no significant offset (median $\rvDzMedianAll$) and have a normalized median absolute deviation of $\sigma_{\rm NMAD}=\zaccSigma$, or \zaccSigmaKms~km~s$^{-1}$, about half of the G150 resolution element at $1.3\um$. The normalized median absolute deviation is 1.4826 times the median absolute deviation. We use this value as the redshift precision throughout. The reference galaxies are brighter than most emitters, and Appendix~\ref{sec:selection} describes the purity correction for fainter sources.

The agreement also depends on the anchor line, and single-line \OII\ identifications are particularly uncertain: the \OII\ doublet is not resolved at the G150 resolution, and above $z\simeq2.8$ no other strong line falls in the band to confirm it. Against the NIRSpec redshifts alone, the robust redshifts agree for \nRobOkHa\ of \nRobRefHa\ \Ha\ emitters, \nRobOkOIII\ of \nRobRefOIII\ \OIII\ emitters, and \nRobOkOII\ of \nRobRefOII\ \OII\ emitters. Among all line candidates identified as \OII\ with a NIRSpec redshift, however, only \nOIICandOk\ of \nOIICandRef\ agree, so single-line identifications remain challenging in these data, as in HST slitless surveys, where the false-positive rate of single-line redshifts can reach about 50\% \citep{baronchelli_identification_2020,baronchelli_identification_2021,boyett_emission-line_2024}.

The full line-candidate sample is much less pure. For these comparisons we use the NIRSpec galaxies and the wider tolerance of $\zTol(1+z)$. The best line identification agrees with NIRSpec for \purityLineAll\ of the \nLineRef\ matched line candidates and for \purityClean\ of the \nCleanRef\ matched clean candidates. Most disagreements arise from contamination residuals, and only \nMisIDOIIIasHa\ of the \nLineWrong\ disagreements are \OIII\ misidentified as \Ha.

For all extracted galaxies, $z_{\rm best}$ is much less reliable, but its calibrated probabilities select a nearly pure subset. Of the extracted NIRSpec galaxies that receive a $z_{\rm best}$, \zbestPurity\ are correct (its purity), and of those whose NIRSpec redshift places \Ha\ or \OIII\ in the band, \zbestCompl\ receive a correct $z_{\rm best}$ (its completeness). We use the NIRSpec redshifts to estimate the reliability of each $z_{\rm best}$ solution before assigning grades (Appendix~\ref{sec:lineid}). In cross-validation over the same NIRSpec galaxies, \gradeAPurity\ of the grade-A redshifts are correct (purity), and \gradeACompl\ of the in-band NIRSpec galaxies receive a correct grade-A redshift (completeness). For grades~A and B combined, the purity is \gradeABPurity\ and the completeness \gradeABCompl. Grade~A is therefore highly pure but recovers only a minority of the in-band galaxies.

The robust sample recovers only a minority of the reference galaxies whose \Ha\ or \OIII\ line falls within the Roman band. Of the \nRefInband\ NIRSpec galaxies in this interval, about \fracInbandDetect\ have the line detected at S/N~$\geq5$, and \complInband\ enter the robust sample with an agreeing redshift. All of these galaxies have extracted Roman spectra, so the losses occur in the line detection and in the robust selection: NIRSpec detects fainter lines than these Roman data, and the robust tests favor purity over completeness (Section~\ref{sec:selection_cuts}).

\subsection{Released catalogs} \label{sec:catalogs}

We release two automatically generated catalogs with this paper, which will be available at \url{https://romanxyz.org} upon publication, together with the \romanxyz\ code (Appendix~\ref{app:reduction}). The photometric catalog lists the \nDirectSources\ sources of the direct catalog with their positions, sizes and flags, their aperture, Kron and total fluxes in the seven Roman bands, the matched HSC, Euclid and NIRCam photometry, and photometric redshifts and rest-frame colors (Section~\ref{sec:ion_density}). The emission-line catalog lists the \nSpectra\ extracted sources with their candidate emission lines and line fluxes, $z_{\rm best}$ with its calibrated probability and grade, and a flag that marks the emitters that pass the robust line tests of Section~\ref{sec:selection_cuts}. The \nSample\ robust emitters of this paper do not include redshifts without a posterior mode, sources on imaging artifacts and anchor lines other than the four listed there. It also links to the 1-D and 2-D spectra and the line stamps, per-exposure cutouts around each emission line (Section~\ref{sec:sci_kin}). Section~\ref{sec:zperf} gives the purity and completeness of these selections. Ding et al.\ (in preparation) will present a high-purity line-emitter catalog built from these spectra.

\section{The Cosmic Web} \label{sec:sci_lss}

\begin{figure*}[!t]
    \centering
    \includegraphics[width=\textwidth]{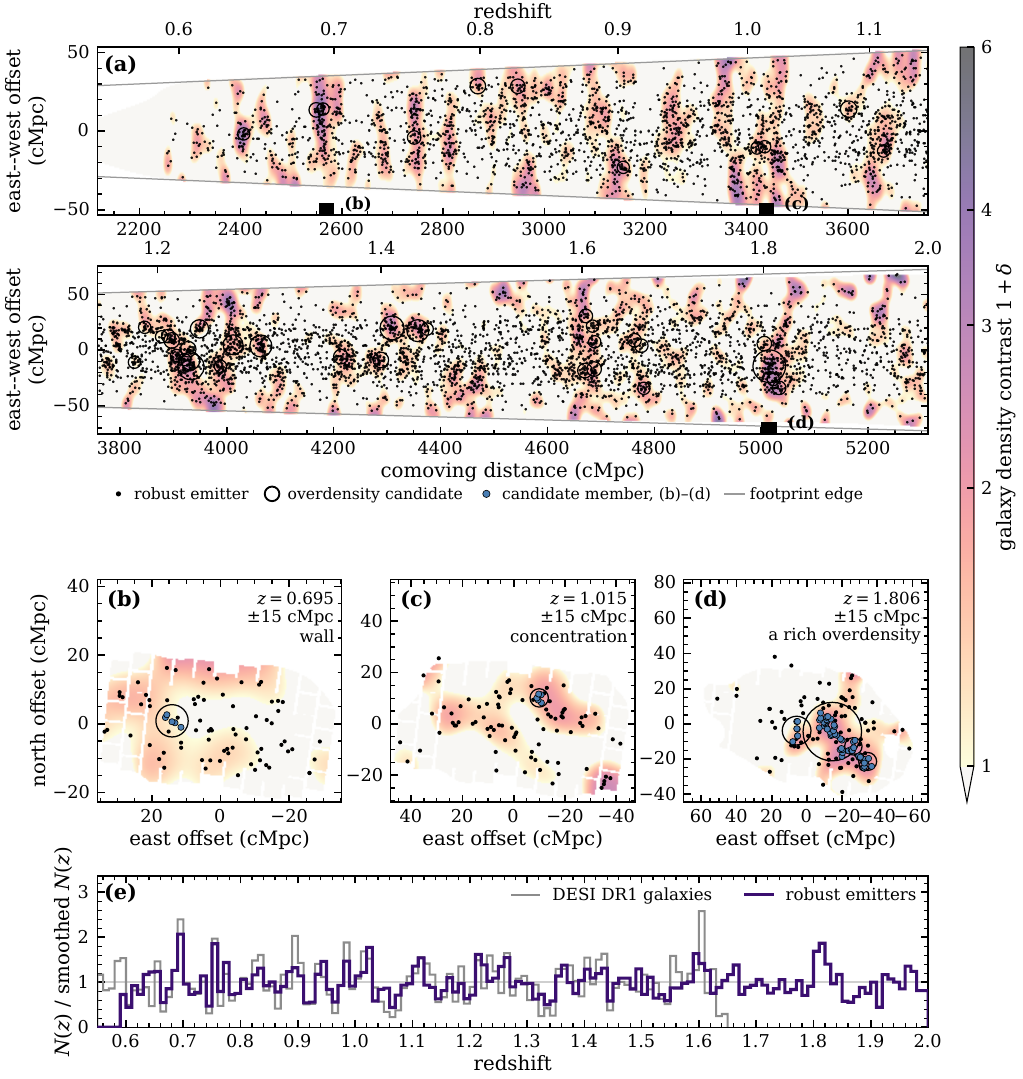}
    \caption{
    The three-dimensional density field of the robust sample. The color is the density contrast $1+\delta$: the density of robust emitters smoothed with a Gaussian of \mapSigmaPerp~cMpc across and \mapSigmaLos~cMpc along the line of sight, divided by the same density smoothed over \mapSigmaRef~cMpc along the line of sight (Section~\ref{sec:sci_lss}). Both fields are zero outside the footprint and are smoothed in the same way across the sky, so the ratio needs no correction near the footprint edges. Regions where too few galaxies are expected are blank. Open circles are the overdensity candidates: in (a), with sizes proportional to their numbers of members, those with at least \mapCandMinShow\ members, and in (b)--(d), circles enclosing their members, which are drawn in blue. \textbf{(a)}: Comoving distance against the east--west comoving offset, summed over the north--south direction, for the \mapNCone\ robust emitters at $\mapZLo<z<\mapZHi$. Dark grey lines mark the footprint edges, and black bars the slices of (b)--(d). \textbf{(b)--(d)}: Sky maps of slices $\pm\mapSliceHalf$~cMpc thick (about $\pm\mapSliceDvCand$~km~s$^{-1}$ at the redshift of the rich overdensity), centered on the $z\simeq0.69$ wall, the $z\simeq1.01$ concentration and a rich overdensity in the $z\simeq1.81$ wall ($z={}$\mapSliceZ). \textbf{(e)}: Redshift distributions of the robust emitters (purple) and DESI galaxies (grey), each divided by its smoothed version. The correlation of Section~\ref{sec:sci_lss} uses $\desiNzZLo<z<\desiNzZHi$.
    }
    \label{fig:3d}
\end{figure*}

Roman's grism redshifts resolve large-scale structure across \fieldJName\ (Figure~\ref{fig:3d}). The robust sample spans \volumeMpc~cMpc$^{3}$ (comoving Mpc$^{3}$) over $\zLo<z<\zHi$, with a line-of-sight precision of \zaccSigmaMpc~cMpc ($\sigma_z\simeq\zaccSigmaAbs$) at $z=1$. We measure the density contrast $1+\delta$ by smoothing the galaxy distribution with a Gaussian kernel of \mapSigmaPerp~cMpc across and \mapSigmaLos~cMpc along the line of sight, then dividing by the same field smoothed over \mapSigmaRef~cMpc along the line of sight. The kernel is wider along the line of sight because the redshift errors (\zaccSigmaMpc~cMpc) and peculiar velocities blur the galaxy positions in that direction. This reference retains the same sky pattern, including the deeper F146 area, so the contrast compares each position with galaxies in front of and behind it.

Walls dominate the density field (Figure~\ref{fig:3d}a). These sheet-like overdensities lie at nearly fixed redshifts and extend across the field, for example at $z\simeq0.69$, 1.01 and 1.81. To find compact overdensities, we compute for each galaxy a surface density from the comoving distance to its \kNeighbor th nearest neighbor within $\pm\losWindow$~cMpc along the line of sight. We normalize it by the same density at \nRandom\ random positions in the footprint at that redshift. Galaxies whose logarithmic density lies more than $\overdensThresh\sigma$ above that of the random positions at similar redshift ($|\Delta z|<0.15$), and that are separated by $\leq$\fofLink~cMpc, form an overdensity candidate. \overdensSentence\ Figure~\ref{fig:3d}a marks the \mapNCandShown\ candidates with at least \mapCandMinShow\ members at $z<\mapZHi$. Panels b--d cut through the structures discussed here: the $z\simeq0.69$ wall that DESI also traces, the $z\simeq1.01$ concentration, and the richest candidate, at $z=\farCandTopZ$ in a wall at $z\simeq1.81$. The three slices contain \mapSliceNCand\ candidates with \mapSliceNMem\ members.

The concentration at $z=\lssZoneLo$--\lssZoneHi\ contains \nLSSZone\ robust or grade-A galaxies, where the smoothed redshift distribution predicts \nLSSZoneExp. They spread over \lssZoneSpanArcmin$'$ (\lssZoneSpanMpc~cMpc) of the field, which suggests a sheet or a chain of groups. The NEXUS NIRSpec redshifts in the same area (\nNIRSpecLSS\ galaxies) independently confirm two other spikes, at $z\simeq\nirspecSpikeLoZ$ and $\nirspecSpikeHiZ$, but show only a weak excess at $z\simeq\nirspecSpikeZoneZ$ (\nirspecSpikeZoneN\ galaxies where \nirspecSpikeZoneExp\ are expected). \Ha\ at this redshift falls at $\lssZoneLamLo$--$\lssZoneLamHi\um$, where the pseudo-peak of cool stars mimics \Ha\ (Section~\ref{sec:selection_cuts}). After we remove stars, the remaining galaxies have line strengths, widths and sizes similar to those of their neighbors in redshift, and their line centers are spread over the whole interval, as expected for galaxies, whereas a stellar feature would sit at a fixed wavelength. Because our redshift precision does not resolve group velocity dispersions, we give no mass estimates. A third concentration lies at $z\simeq\nirspecSpikeFarZ$. Within $\pm0.005(1+z)$ of this redshift, the robust or grade-A sample has \romanSpikeFarN\ galaxies spread across the field, where \romanSpikeFarExp\ are expected, and \farCandN\ overdensity candidates lie at $1.77<z<1.83$. The richest of them, with \farCandTopN\ members at $z=\farCandTopZ$, is the richest candidate in the field. The NEXUS NIRSpec redshifts also show a redshift peak near $z\simeq\nirspecSpikeFarZ$, with \nirspecSpikeFarN\ galaxies where \nirspecSpikeFarExp\ are expected. 

DESI independently recovers the walls in the Roman map. We compare the redshift distribution of the \desiRomNNz\ robust emitters at $\desiNzZLo<z<\desiNzZHi$ with that of the \desiNNz\ DESI galaxies in the same range that are not among the Roman robust emitters. To isolate the spikes, we bin each distribution at $\Delta z=\desiNzBin$ and divide it by a version smoothed with a Gaussian of $\sigma_z=\desiNzSmooth$ (Figure~\ref{fig:3d}e). The spikes line up, with a correlation of $r=\desiNzR$, \desiNzSig\ standard deviations above the correlations obtained by shifting the DESI series in redshift. DESI also recovers the $z\simeq1.01$ structure, with \desiNZone\ galaxies at $z=\desiZoneZLo$--\desiZoneZHi\ where \desiExpZone\ are predicted. A DESI spike at $z=\desiGapZLo$--\desiGapZHi\ that the robust sample lacks lies mostly outside the deep F146 area, where robust emitters are sparse. DESI quasars lie in regions as dense as, or marginally denser than, those of the robust emitters. At the redshifts of the \qsoN\ DESI DR1 quasars in the footprint \citep{desi_collaboration_data_2026}, the median contrast is \qsoDlogGal$\pm$\qsoDlogGalErr~dex above that of redshift-matched robust emitters. The redshift interval with the largest quasar excess, $z=\qsoSpikeZLo$--\qsoSpikeZHi, with \qsoNSpike\ quasars where \qsoNSpikeExp\ are expected, contains two overdensity candidates, at $z\simeq1.41$ and 1.44. Ma et al.\ (in preparation) will analyze this structure in detail.

\section{\Ha\ and \OIII\ Number Counts} \label{sec:sci_lf}

\begin{figure*}[!t]
    \centering
    \includegraphics[width=\textwidth]{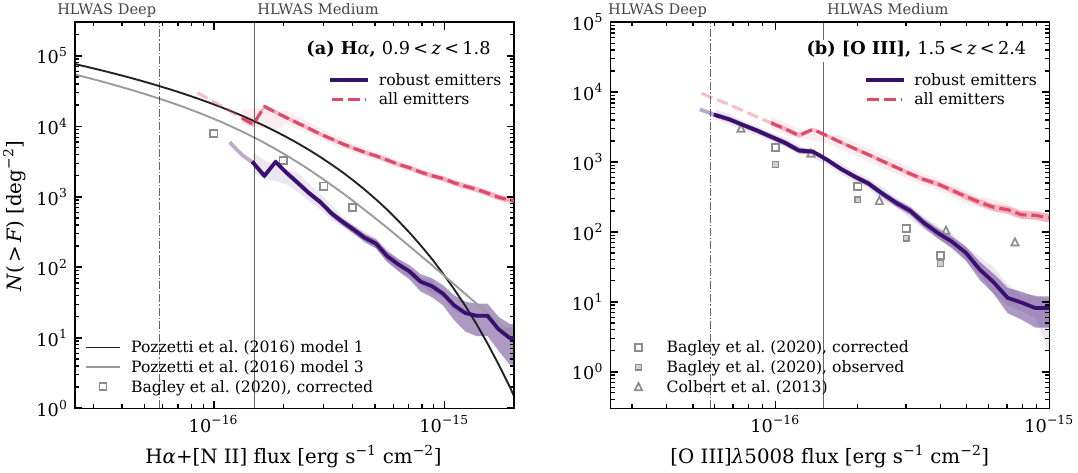}
    \caption{
    Cumulative number counts, corrected for purity, completeness and host extraction. \textbf{(a)}: \Ha+\NII\ counts at $0.9<z<1.8$ of robust (solid) and all (dashed) emitters, with Pozzetti et al.\ (2016) models 1 and 3 and, for comparison only, the corrected HST counts of Bagley et al.\ (2020) at their own redshift range. \textbf{(b)}: \OIII$\lambda5008$ counts at $1.5<z<2.4$, with Bagley et al.\ (2020) and Colbert et al.\ (2013), also for comparison only. These HST samples count galaxies with both lines as \Ha\ emitters. The curves start where the completeness of the deep area reaches half its maximum and are faded where it stays below 80\% of its maximum. The step near $1.7\times10^{-16}$~\ergcms\ marks where the outer area starts to contribute. Dark bands give the Poisson and cosmic-variance errors (for \Ha\ also the purity-model term), and light bands the range of the systematic variants (Section~\ref{sec:sci_lf}). Vertical lines mark the HLWAS Medium and Deep $5\sigma$ limits, and the Deep limit lies below our completeness limit.
    }
    \label{fig:lf}
\end{figure*}

The \Ha\ and \OIII\ number counts provide a direct comparison with forecasts for Roman and Euclid at the depths of the HLWAS (Figure~\ref{fig:lf}; \citealp{observations_time_allocation_committee_roman_2025}). At these redshifts, the forecasts rely on models of the emission-line population \citep{pozzetti_modelling_2016,wang_high_2022,euclid_collaboration_euclid_2025-1,euclid_collaboration_euclid_2025}. We measure the counts for two selections, the robust emitters and all line candidates, correcting each for purity and completeness. The \Ha\ counts depend strongly on the selection and on the line-flux scale.

The counts use the line fluxes measured from the 2-D spectra (Section~\ref{sec:reduction_summary}). At $R\approx700$, the \NII\ doublet is only partly resolved from \Ha. The line search fits this blend with one Gaussian, whose center and width set the spectral profile of the 2-D model. The resulting flux measures \Ha+\NII: in the tests with artificial sources and in joint fits of bright emitters, its ratio to the \Ha+\NII\ flux does not change with \NII/\Ha\ (Appendix~\ref{sec:fluxcal}). We therefore give the counts in \Ha+\NII\ flux. Comparisons that require \Ha\ alone use the WISP convention $F({\rm H}\alpha)=\lfNIIfac\,F({\rm H}\alpha+[{\rm N\,II}])$ \citep{colbert_predicting_2013}.
The all-emitter sample contains the \lfNHa\ on-trace line candidates whose best identification is \Ha\ and whose line S/N in the 2-D measurement is at least 5. Of these, \lfNHaRob\ meet the robust selection and have a 2-D S/N~$\geq\lfKRob$, corresponding to their 1-D threshold of 10. The two S/N differ because the matched filter combines the per-exposure 2-D spectra with the direct-image profile, whereas the 1-D measurement uses the optimal 1-D spectrum.

We calculate the cumulative counts as $N(>F)=\sum w/A$, with $w=P/(CH)$, where $P$ is the probability that the redshift is correct, $C$ the completeness measured from artificial sources, and $H$ the probability that the host galaxy enters the extracted catalog (Appendix~\ref{sec:selection}). The area $A$ includes only the parts of the footprint that are complete at flux $F$ (Appendix~\ref{sec:selection}). Above the completeness limit of the outer area, it is the counts area of Section~\ref{sec:obs_obs}, \lfArea~deg$^{2}$. Between the limits of the two areas, it is the deep area alone, \lfAreaDeep~deg$^{2}$. For \Ha, the outer area is incomplete at both HLWAS limits (Appendix~\ref{sec:selection}), so the counts at these limits use only the deep area, which is itself incomplete at the Deep limit.
The \Ha\ errors combine Poisson noise, uncertainty in the purity model, and cosmic variance. We estimate the purity uncertainty by refitting the model to bootstrap resamples of the reference galaxies. The \OIII\ errors combine weighted Poisson noise and cosmic variance (\oiiiCntCVLo--\oiiiCntCVHi\%), without the purity-model term, which is a few percent for \Ha. We compute the cosmic variance from the linear matter power spectrum in a box of the comoving volume of the redshift interval, assuming a linear bias of 2 for these bright emitters. We assess the systematic uncertainty by repeating the counts with the line-flux scale at the edges of its uncertainty, and with the line-flux scale, the completeness, the purity weights and the \NII/\Ha\ ratio all at the edges of their uncertainties in the same direction. Table~\ref{tab:counts} gives the resulting ranges at the Medium-tier limit, and the light bands in Figure~\ref{fig:lf} show them at all fluxes.

At the Medium-tier limit of \hlwasFluxMedium~\ergcms\ ($5\sigma$), the corrected counts at $0.9<z<1.8$ are \haCountsMediumEuclidAll$\pm$\haCountsMediumEuclidAllErr\ (all emitters) and \haCountsMediumEuclidRob$\pm$\haCountsMediumEuclidRobErr\ (robust emitters) per deg$^{2}$. Both are corrected for purity and completeness, but the two selections keep different kinds of lines. The robust counts are \haAllRobRatioMedium\ times lower at the Medium limit, because the robust selection rejects broad and contaminated lines. The completeness correction does not recover this loss, because the artificial lines are narrow and clean. Of the \lfNBright\ all-sample emitters above $6\times10^{-16}$~\ergcms, \lfBrightFWHMFrac\ have FWHM~$\geq100$~\AA\ and \lfBrightContamFrac\ a contamination share above 0.2, and only \lfBrightRob\ enter the robust sample. The all-emitter sample, in contrast, keeps false lines that its purity calibration does not catch. Above $10^{-15}$~\ergcms, its \Ha\ counts lie more than ten times above every model. Only \haAllBrightRob\ of the \haAllBrightN\ emitters there are robust, and the purity model has almost no NIRSpec reference galaxies at these fluxes, so this part of the curve is an upper bound. Because both selections share the completeness model, flux scale and field, their difference, which is much larger than the range of the systematic variants, reflects the selections themselves.

On the measured flux scale, the all-emitter \Ha\ counts are broadly consistent with the \citet{pozzetti_modelling_2016} models, lying between them, and the robust counts lie below all of them. The all-emitter counts are \haCountsMedPozCRatio\ times model~3 and \haCountsMedPozARatio\ times model~1 (Table~\ref{tab:counts}). At $\lfZHaLo<z<0.9$, below the redshift range of the Euclid forecasts, the all-emitter counts at the Medium-tier limit, \haCountsMediumLowAll~deg$^{-2}$, also lie between models~3 and 1 (\haCountsMediumLowPozC\ and \haCountsMediumLowPozA~deg$^{-2}$). The Deep-tier limit of \hlwasFluxDeep~\ergcms\ is below the completeness limit even in the deep area, so Table~\ref{tab:counts} gives the observed purity-weighted counts there without a completeness correction. A line at the Medium-tier limit has S/N~$\approx\snrMediumHere$ in our data but only $\approx5$ in the HLWAS Medium tier, whose limit is defined at $5\sigma$, so the identification completeness and purity have to be assessed separately at the survey depth.

The two selections bracket the Galacticus forecasts used to design the HLWAS \citep{zhai_prediction_2019,wang_high_2022}: above an \Ha\ flux without \NII\ of $2\times10^{-16}$~\ergcms\ at $\litZhaiZLo<z<\litZhaiZHi$, we count \haCmpZhaiAll\ (all) and \haCmpZhaiRob\ (robust) emitters per deg$^{2}$, compared with \litZhaiTwoLo--\litZhaiTwoHi~deg$^{-2}$ predicted with two models of the dust attenuation, calibrated on the observed \Ha\ luminosity functions at all redshifts or at high redshift only. At $0.9<z<1.6$, the completeness-corrected WISP count of \litBagleyHaCorr~deg$^{-2}$ \citep{bagley_hst_2020} also lies between our robust and all-emitter values of \haCmpBagleyRob\ and \haCmpBagleyAll.

The absolute counts also depend on the line-flux scale. The tests with artificial sources recover only \lfRhoHa\ of the input \Ha+\NII\ flux (Appendix~\ref{sec:fluxcal}). The deficit is independent of \NII/\Ha, and the isolated \OIII\ line loses a similar fraction, so \NII\ blending does not explain it. Its cause remains unknown, and we report the counts on the measured flux scale.
Synthetic photometry tests only the continuum scale, and the \Ha\ fluxes of bright emitters observed by Euclid allow a deficit of this size but do not require it (Appendix~\ref{sec:fluxcal}). If the deficit also holds for the real lines, the Medium-tier limit corresponds to a measured flux of $\haCountsMedRhoFlux\times10^{-16}$~\ergcms. The counts then become \haCountsMedRhoRob\ (robust) and \haCountsMedRhoAll\ (all) per deg$^{2}$, or \haCountsMedRhoRobPozC\ times model~3 and \haCountsMedRhoAllPozA\ times model~1, respectively. The deficit affects comparisons with other surveys more than comparisons within the field. The counts also depend on the redshift structure of this single field (Section~\ref{sec:sci_lss}) and on galaxies too faint in the imaging to enter the extracted sample (Appendix~\ref{sec:selection}).

For the \OIII\ counts, we measure the resolved $\lambda5008$ line, separately from $\lambda4960$, at the redshift of each emitter anchored on \Ha, \OIII, or \Hb. Including all three anchor lines is necessary because the line search assigns most \OIII\ emitters below $z=\lfZHaHi$ to \Ha. We multiply the 1-D flux by \lfFluxScale\ to place it on the flux scale of the 2-D measurements. We apply the same purity, completeness and host-extraction corrections to the \oiiiNAll\ all-sample objects with \OIII\ S/N~$\geq5$ and the \oiiiNRob\ robust emitters with S/N~$\geq10$. At $1.5<z<2.4$ and above $2\times10^{-16}$~\ergcms, the corrected counts are \oiiiCntAll\ (all) and \oiiiCntRob\ (robust) per deg$^{2}$. The robust value is comparable to the completeness-corrected count of \litBagleyOIIICorr~deg$^{-2}$ from WISP and 3D-HST \citep{bagley_hst_2020}. Those galaxies, however, are selected from HST spectra with their own redshift ranges, and a galaxy detected in both \Ha\ and \OIII\ is counted only as an \Ha\ emitter, so we show these counts for comparison only. We do not give \OII\ counts because many \OII\ identifications rest on a single line and are less reliable at this point (Section~\ref{sec:zperf}).

\begin{deluxetable}{lcccc}
\tablecaption{\Ha\ and \OIII\ number counts at the HLWAS line-flux limits \label{tab:counts}}
\tablehead{
\colhead{Limit\rule{66.0pt}{0pt}} & \colhead{\rule{33.4pt}{0pt}Robust\rule{33.4pt}{0pt}} & \colhead{\rule{33.4pt}{0pt}All\rule{33.4pt}{0pt}} & \colhead{\rule{33.4pt}{0pt}Model 1\rule{33.4pt}{0pt}} & \colhead{\rule{33.4pt}{0pt}Model 3\rule{33.4pt}{0pt}}
}
\startdata
\multicolumn{5}{l}{\Ha+\NII, $0.9<z<1.8$} \\
Medium (\hlwasFluxMedium) & \haCountsMediumEuclidRob\cntSystHaEuclidRob & \haCountsMediumEuclidAll\cntSystHaEuclidAll & \haCountsMediumEuclidPozA & \haCountsMediumEuclidPozC \\
Deep (\hlwasFluxDeep) & \haCountsDeepEuclidRob & \haCountsDeepEuclidAll & \haCountsDeepEuclidPozA & \haCountsDeepEuclidPozC \\
\multicolumn{5}{l}{\Ha+\NII, $\lfZHaLo<z<0.9$} \\
Medium (\hlwasFluxMedium) & \haCountsMediumLowRob\cntSystHaLowRob & \haCountsMediumLowAll\cntSystHaLowAll & \haCountsMediumLowPozA & \haCountsMediumLowPozC \\
Deep (\hlwasFluxDeep) & \haCountsDeepLowRob & \haCountsDeepLowAll & \haCountsDeepLowPozA & \haCountsDeepLowPozC \\
\multicolumn{5}{l}{\OIII$\lambda5008$, $1.5<z<2.4$} \\
Medium (\hlwasFluxMedium) & \oiiiCountsMediumRob\cntSystOIIIRob & \oiiiCountsMediumAll\cntSystOIIIAll & \nodata & \nodata \\
Deep (\hlwasFluxDeep) & \oiiiCountsDeepRob & \oiiiCountsDeepAll & \nodata & \nodata \\
\enddata
\tablecomments{Cumulative counts per deg$^{2}$ above the HLWAS $5\sigma$ line-flux limits (in \ergcms, for the \Ha+\NII\ or \OIII$\lambda5008$ flux on the scale of the 2-D measurements), rounded to two significant figures. The first \Ha\ block covers $0.9<z<1.8$, the range of the Euclid forecasts, and the second the lower redshifts where \Ha\ is in the band. Each corrected count uses the parts of the footprint that are complete at its flux (Appendix~\ref{sec:selection}). For \Ha\ at the Medium limit, this is the deep area of \lfAreaDeep~deg$^{2}$. The Medium rows are corrected for purity, completeness and host extraction. Their ranges are those of the systematic variants (Section~\ref{sec:sci_lf}): the flux scale changed by $\pm\fluxScaleVarPct\%$ (the calibration and epoch terms of Appendix~\ref{sec:fluxcal} in quadrature), and, all in the same direction, this flux-scale change, the flux of 50\% completeness, $F_{50}$, multiplied by $f=\lfVarFFiftyLo$ or \lfVarFFiftyHi\ with the maximum completeness $c_{\rm max}$ replaced by $\lfVarCmaxRule$ (Appendix~\ref{sec:selection}), the purity weights at the \lfVarPurLo{}th and \lfVarPurHi{}th percentiles of their bootstrap distributions, and the \Ha\ fraction of the \Ha+\NII\ flux, \lfNIIfac, replaced by 0.67 or 0.77. The \OIII\ Medium limit lies near the completeness limits, so its ranges are asymmetric. The Deep limit lies below our completeness limit, so the Deep rows are observed purity-weighted counts of the deep area without a completeness correction. The model columns are Pozzetti et al.\ (2016) models 1 and 3 (model 2 equals model 1 at the Medium limit), evaluated at $\lfNIIfac\times$ the limit in \Ha\ flux. Errors, uncorrected counts and counts at other fluxes are in the machine-readable files \texttt{counts\_halpha.ecsv} and \texttt{counts\_oiii.ecsv}.}
\end{deluxetable}
\section{Diverse Galaxies} \label{sec:ion}

The catalog includes galaxies with a range of emission-line strengths and ratios, compact broad-line AGN, and extended sources with resolved line emission. We describe these populations here and compare the properties of galaxies across environments in Section~\ref{sec:tracer}. Companion papers will study the broad-line AGN and the kinematics of the resolved galaxies.

\begin{figure*}[!t]
    \centering
    \includegraphics[width=\textwidth]{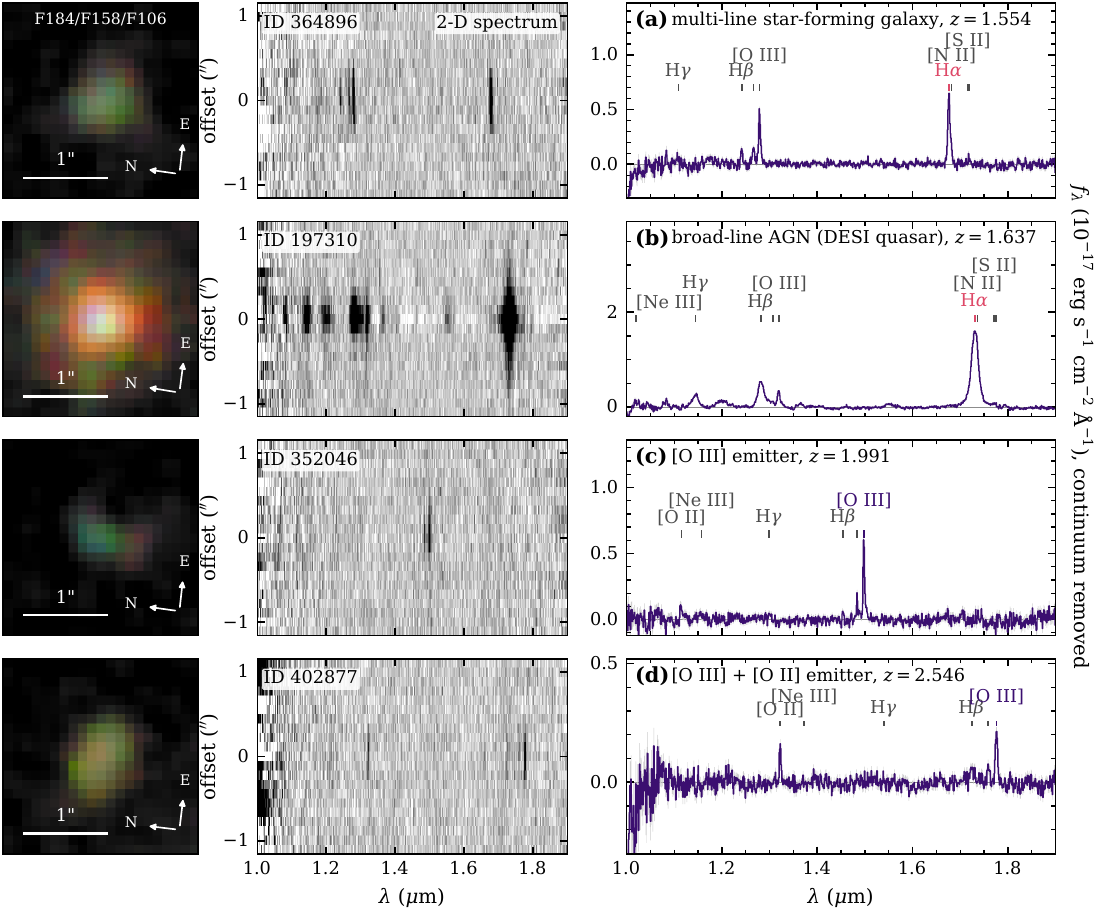}
    \caption{
    Four example spectra (Section~\ref{sec:ion}): F184/F158/F106 color cutout, combined 2-D spectrum, and the 1-D spectrum obtained using optimal extraction. In this display, the spectra are filtered with the continuum filter of Appendix~\ref{sec:extraction}, which may also remove part of the broad \Ha\ wings in (b). The cutout is drawn in the frame of the 2-D spectrum, with wavelength increasing to the right, which is mirror-reversed relative to the sky and to Figure~\ref{fig:rgb}b (arrows mark north and east). Labeled ticks mark the expected wavelengths of the lines at the adopted redshift, with the anchor line in color.
    }
    \label{fig:examples}
\end{figure*}

Figure~\ref{fig:examples} shows four examples of galaxies detected in this work, selected by line S/N and visual inspection. ID~\exampleMultiID\ at $z=\exampleMultiZ$ has \exampleMultiNlines\ lines (\exampleMultiLines), with the \NII\ and \SII\ doublets resolved from \Ha\ at $R\approx770$. ID~\exampleBroadID\ at $z=\exampleBroadZ$ is a compact broad-line AGN (F146~$=\exampleBroadMag$) and a DESI quasar at the same redshift. Its broad \Ha\ component has an intrinsic FWHM of about \exampleBroadFWHM~km~s$^{-1}$, and broad \Hb\ and a blue continuum are also visible. ID~\exampleOIIIID\ at $z=\exampleOIIIZ$ has its redshift from the resolved \OIII\ doublet, and ID~\exampleHzID\ at $z=\exampleHzZ$ shows \exampleHzLines, which give the \OIII/\OII\ ratio.

\subsection{Emission-line strengths and ratios} \label{sec:ion_xi}

The emission-line strengths and ratios describe the ionized gas and the recent star formation of these galaxies. The rest-frame equivalent widths, EW$_0$, of \Ha\ and \OIII$\lambda5008$ compare each line with the nearby optical continuum, the \OIII/\OII\ ratio traces the gas excitation, and the \Ha-to-UV ratio compares the recombination emission with the rest-frame UV continuum. We measure the line fluxes by fitting the optimal 1-D spectra (Appendix~\ref{sec:fluxcal}). The grism continuum of these faint galaxies is too noisy for the equivalent widths, so we estimate the continuum from the F106, F158 and F184 photometry after subtracting the emission-line contribution. Where \OII, \Hb\ and the \OIII\ doublet all fall in the band, at $z=\zOxyLo$--\zOxyHi, the median line ratios of the \nOxyStack\ galaxies with \OIII\ at S/N~$\geq5$, including those with undetected \OII, whose fluxes we measure at the known redshift, give $\log{\rm O32}=\oxyStackOThreeTwo$, where O32 is the \OIII$\lambda\lambda4960,5008$/\OII$\lambda\lambda3727,3729$ flux ratio without dust correction. This value is higher than the medians of spectroscopic samples at $z\sim2$--3 \citep{steidel_strong_2014,shapley_mosdef_2015,strom_nebular_2017}, as expected for an \OIII-selected sample without dust correction, and JWST spectra of extreme emission-line galaxies show similarly high O32 and \Ha-to-UV ratios \citep{boyett_extreme_2024}. Ding et al.\ (in preparation) will present the extreme emission-line galaxies in these data.

The \Ha-to-UV ratio measures the ionizing photon production efficiency, $\xi_{\rm ion}=\dot N_{\rm ion}/L_{\nu}(1500\,\mbox{\AA})$, and we denote its value without a dust correction by $\xi_{\rm ion}^{\rm obs}$. Assuming Case~B recombination and no escape of ionizing photons, $\dot N_{\rm ion}=7.28\times10^{11}\,L({\rm H}\alpha)$~s$^{-1}$ (erg~s$^{-1}$)$^{-1}$ \citep{leitherer_synthetic_1995}.
We take $L({\rm H}\alpha)$ to be \lfNIIfac\ times the fitted \Ha+\NII\ luminosity, on the flux scale of the 2-D measurements (Section~\ref{sec:sci_lf}). We measure $\xi_{\rm ion}$ for \xiN\ \Ha-selected robust emitters at $1.0<z<1.85$ (median $z=\xiZMed$) with both \Ha\ and \OIII\ detected at S/N~$\geq\xiSnrRobust$ and with UV photometry from the merged catalog of the Euclid Q1 release \citep{euclid_collaboration_euclid_2026}. The UV luminosity at 1500~\AA\ comes from a power law fitted to the $u$, $g$ and $r$ fluxes (Appendix~\ref{app:density_est}).

The median $\log(\xi_{\rm ion}/{\rm Hz\,erg^{-1}})$ is \xiMedNoDust\ before and \xiMedCalz\ after an attenuation correction based on the UV slope, similar to values measured from \Ha\ and the UV continuum for star-forming galaxies at $z\sim2$ \citep{matthee_production_2017,shivaei_mosdef_2018}. The dust correction is uncertain by several tenths of a dex because the fitted UV slopes include the 2175~\AA\ feature \citep{reddy_hduv_2018}. If the line-flux deficit found in the artificial-source tests (Section~\ref{sec:sci_lf}) also applies to real galaxies, the inferred $\xi_{\rm ion}$ values would increase by about 0.1~dex. Galaxies with stronger lines have higher \Ha-to-UV ratios: $\xi_{\rm ion}^{\rm obs}$ rises with the \Ha\ and \OIII\ equivalent widths, as NIRISS slitless spectra of line-selected galaxies at $1.3<z<2.6$ also show \citep{jaiswar_outthere_2026}.

\subsection{Broad-line AGN and LRD-like sources} \label{sec:agn}

The spectra also reveal broad-line AGN. JWST/NIRCam slitless spectra from the FRESCO and CONGRESS surveys have revealed an abundant population of broad-\Ha\ emitters at $z\approx4$--6 in GOODS-N \citep{zhang_abundant_2026}, whose host galaxies appear undermassive for their black holes \citep{ma_undermassive_2026}. We search for similar sources at lower redshift, selecting compact broad-line emitters (CBEs; \citealt{mascia_ionizing_2026,zhu_ly_2026}): compact, isolated sources whose \Ha\ line needs a broad component with an intrinsic FWHM of at least 1200~km~s$^{-1}$ in a fit to the decontaminated spectrum (Appendix~\ref{sec:lineid}). In total, \nCBETierOneAll\ sources pass these tests, and \cbeLFNBefore\ of these compact broad-\Ha\ emitters lie at $\cbeZLo\leq z<\cbeLFZHi$, including \cbeLFNVeto\ DESI quasars such as ID~\exampleBroadID\ (Figure~\ref{fig:examples}b). Some candidates resemble the red, compact broad-line sources found with JWST, the LRDs \citep{matthee_little_2024,greene_uncover_2024,zhang_abundant_2026,ma_undermassive_2026}. We call a candidate LRD-like when its rest-optical continuum is red, with $f_\lambda\propto\lambda^{\beta_{\rm opt}}$ and $\beta_{\rm opt}>\lrdBetaOptMin$ fitted to the F106, F158 and F184 photometry after removing the \Ha\ contribution (for a power law, F158$-$F184~$>\lrdColorMin$~mag), or its broad Balmer decrement \Ha/\Hb\ is at least \lrdBalmerDecMin, and neither measurement contradicts the other. Of the \cbeLFNgtFourTwoBeforeN\ candidates above $10^{\cbeLFLogLCut}$~erg~s$^{-1}$ in broad \Ha, \cbeLFNgtLRDN\ are LRD-like, so LRD-like sources are a minority of the luminous broad-line candidates in this field. Paper~II (Liu et al., in preparation) will present one robust LRD candidate in these data.
We remove the candidates from the samples of target galaxies in Section~\ref{sec:tracer} but keep them as tracers of the density and in the number counts. AGN without broad lines remain in all samples.

\subsection{Resolved line maps and kinematics} \label{sec:sci_kin}

The grism resolves the line emission within extended galaxies. Each part of a galaxy is dispersed from its own position, so the 2-D spectrum of a resolved line shows the spatial structure perpendicular to the dispersion direction and, along the dispersion axis, the changes of the radial velocity and velocity dispersion across the galaxy. For \Ha\ at $z=\lmapZMin$--\lmapZMax, one pixel along the dispersion corresponds to \kinKmsPerPixHi--\kinKmsPerPixLo~km~s$^{-1}$. Rotation can therefore tilt the line image relative to the direct image. The spatially resolved grism spectra thus constrain a galaxy's two-dimensional velocity field, which kinematic fits model directly. In kinematic lensing, this velocity field is modeled jointly with the observed image to measure the gravitational shear along the line of sight \citep{xu_kinematic_2023}.

\begin{figure*}[!t]
    \centering
    \includegraphics[width=\textwidth]{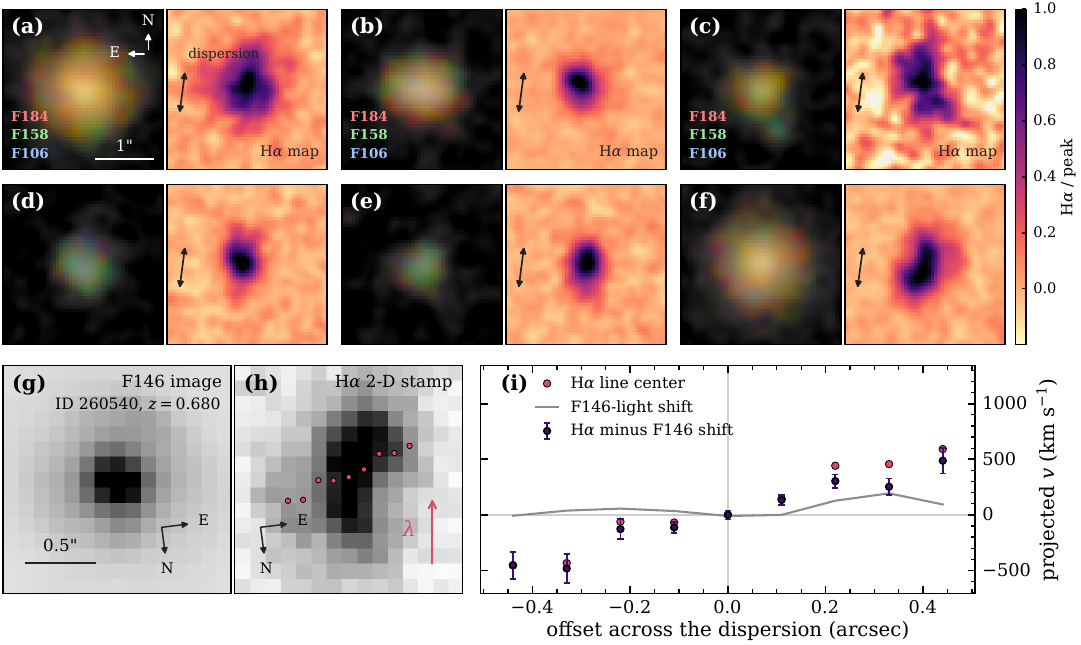}
    \caption{
    \Ha\ line maps and a candidate velocity gradient. All panels come from exposures at nearly a single roll angle (the second roll is only \rollSepDeg$^{\circ}$ away). \textbf{(a)--(f)}: F184/F158/F106 color image and \Ha\ map of IDs \lmapIDs, north up, east left, \lmapField\arcsec\ across. Each map is smoothed for display and divided by its peak value, and the double arrow in each map marks the dispersion direction, along which the line width and \NII\ stretch the maps. \textbf{(g)--(i)}: the galaxy of (f), ID~\kinExOneID. \textbf{(g)}: F146 image in the detector frame of its \Ha\ stamp, as the stamp would look without velocity structure. \textbf{(h)}: Its \Ha\ stamp, with the dispersion shown along the vertical direction, wavelengths increasing upward, and the fitted line center in each column (pink dots). \textbf{(i)}: The line centers as projected velocities (pink dots), the shift of the F146 light along the dispersion (grey line), and the line centers minus that shift (purple, with fit errors).
    }
    \label{fig:kinematics}
\end{figure*}

Because the kinematic fits forward-model the 2-D spectra, we keep every extended emitter whose line is usable, including those that fail the robust line-width and exposure tests, which reject the brightest disks. We select \nKinematic\ galaxies with a line on their own trace at S/N~$\geq\kinSNRMin$, a half-light radius of at least 3~pixels ($\approx\kinReMin\arcsec$) (median \kinReMedian~arcsec, against $0\farcs14$ for the full width at half maximum of the point-spread function, PSF) and a contamination share of at most \kinContamMax, after removing artifacts. Of these, \kinNHa\ are \Ha\ and \kinNOIII\ \OIII\ emitters at $z=\kinZLo$--\kinZHi, and the others are anchored on other lines. Most of the candidates (\kinNConfirmed) have a second line or a grade-A or B redshift. This release includes a catalog of candidate galaxies with resolved kinematics, example line maps (Figure~\ref{fig:kinematics}), and \emph{line stamps}, cutouts on the original detector pixel grid around the dispersed line in each exposure, which \romanxyz\ can extract for any target with a redshift (Appendix~\ref{app:kin}).

Figure~\ref{fig:kinematics}a--f shows \Ha\ maps of \lmapN\ extended emitters, each combining \lmapNexpMin--\lmapNexpMax\ exposures. The line width and \NII\ stretch the maps along the dispersion, so only structure across it is spatial. This structure largely repeats in independent exposures: maps from the \lmapNexpSecond\ exposures of the second roll alone correlate with the main-roll maps at $r=\lmapCorrMin$--\lmapCorrMax.

The tilted \Ha\ line in the 2-D spectrum of ID~\kinExOneID\ at $z=\kinExOneZ$, with $r_{50}=\kinExOneRe$\arcsec, shows a candidate velocity gradient (Figure~\ref{fig:kinematics}g--i). The median line centers on the two sides give a half-amplitude of $\pm\kinRotAmpRaw$~km~s$^{-1}$. Because each part of a galaxy is dispersed from its own position, the light distribution also shifts the line. We estimate this shift in each detector column from the F146 image. Its half-amplitude is only $\pm\kinRotMorphAmp$~km~s$^{-1}$, and subtracting it column by column leaves an apparent half-amplitude of $\pm\kinRotAmp$~km~s$^{-1}$ (Appendix~\ref{app:kin}). The correction assumes that \Ha\ follows the F146 light along the dispersion. \Ha\ clumps could violate this assumption. Spatial variations in \NII/\Ha\ could also shift the apparent line center, because \NII\ lies only about 3~pixels from \Ha. The apparent velocities have no inclination or PSF correction and exceed typical disk rotation speeds, so we treat the example as a candidate velocity gradient, without assigning a rotation speed. Future survey data with several deep exposures at widely separated roll angles would help to reconstruct the velocities.

The HLWAS will provide many such galaxies. Scaled to the HLWAS exposure times (Appendix~\ref{app:kin}), the \Ha\ and \OIII\ candidates give at least \klDensMedAm--2 extended line emitters per arcmin$^{2}$ in the Medium tier and at least \klDensDeepAm--3 in the Deep tier. The lower values require a line S/N~$\geq\klSNRRef$ and a half-light radius of at least $\kinReMin\arcsec$, and the upper values a line S/N~$\geq5$, half-light radii down to about $0\farcs2$ and rough corrections for purity and line completeness. These numbers, from a single field, depend on cosmic variance, the background level and the observing strategy and may increase further after the telescope is fully commissioned and enters science operations. Kinematic measurements, including kinematic lensing, will need forward models of both the continuum and the emission-line morphologies of each galaxy, and spectra taken at widely separated roll angles, as planned for the HLWAS \citep{huang_multiprobe_2026}, to separate the spatial and velocity structure.

\section{Environment and Field Size} \label{sec:tracer}

Several walls of galaxies extend across the Roman field (Figure~\ref{fig:3d}), and a smaller survey might cover only part of a wall and little of its surroundings. Environmental trends at cosmic noon also differ between studies (Section~\ref{sec:intro}), and part of the difference may come from how environment is measured. We use this field to ask which galaxies trace the cosmic web, whether the relation we infer between star formation and environment holds across tracers and scales, and how wide a field is needed to identify the galaxies in the densest environments. Our two tracers are the robust emitters, whose grism redshifts are precise, and a photometric sample that also includes galaxies with weak or no emission lines.

\subsection{Two density tracers} \label{sec:ion_density}

The photometric tracers are the \pzNTracer\ galaxies with Euclid $H<24$ at S/N~$>5$ and $\sigma_z/(1+z)<0.1$. Their redshifts are the Euclid photometric redshifts where a galaxy has a Euclid counterpart, and otherwise our own fit to the Roman, Subaru HSC, Euclid and, where available, JWST/NIRCam photometry (Appendix~\ref{app:pz}). Compared with the NIRSpec or DESI redshifts of \pzNVal\ galaxies, these photometric redshifts scatter by $\sigma_{\rm NMAD}=\pzSigma$ in $\Delta z/(1+z)$, and \pzOutPct\% of them are outliers with $|\Delta z|/(1+z)>0.15$. We compute both densities in the same way: the number of tracers in a redshift slice divided by the number in a broad window along the line of sight, smoothed across the sky with a Gaussian kernel of standard deviation $h$, with each photometric tracer weighted by the fraction of its redshift probability inside the slice. We use slice widths of 25--250~cMpc and kernels of 0.5--8~cMpc, \trNSet\ combinations in all. Both densities are evaluated at the same targets: the robust \Ha\ emitters, for the \Ha\ equivalent width, the \Ha\ star formation rate, from the observed \Ha\ luminosity without a dust correction \citep{kennicutt_star_2012}, and the \Ha-to-UV ratio (Section~\ref{sec:ion_xi}), and the \pzNTarget\ photometric galaxies at $1<z_{\rm phot}<1.85$, for the quiescent fraction from the rest-frame $U-V$ and $V-J$ colors \citep{williams_detection_2009}. Of these galaxies, \pzFqPct\% are quiescent, a minority as in deep near-infrared-selected samples at these redshifts, in which quiescent galaxies dominate only at the highest stellar masses \citep{weaver_cosmos2020_2023}. We measure each trend with a Spearman correlation between the property and the density within bins of redshift, luminosity and depth area, and express it as a significance against random reassignments of the property within the bins (Appendix~\ref{app:pz}).

The two tracers assign different environments to the same galaxies. Grism redshifts resolve structures along the line of sight, whereas photometric-redshift errors smooth them over about \pzLosSmear~cMpc at $z=1.5$, and weighting by the redshift probability cannot recover narrower structure. The photometric density therefore follows predominantly the projected galaxy distribution and varies little between galaxies. At the positions of the emission-line galaxies, its spread is about \pzSpreadRatioLo--\pzSpreadRatioHi\ times smaller than that of the emission-line density for kernels of 2--8~cMpc in a 50~cMpc slice, and the two densities correlate only weakly (Spearman $\rho=\pzRhoMapLo$--\pzRhoMapHi). Tracers are known to differ in this way: density estimators applied to one mock catalog respond to different scales and aspects of the galaxy distribution \citep{muldrew_measures_2012}, and in a protocluster at $z=3.13$, \Lya\ emitters and Lyman-break galaxies trace offset overdensities \citep{shi_how_2019,shi_detailed_2020}.

\subsection{Galaxy properties and environment} \label{sec:tracer_pz}

\begin{figure*}[!t]
    \centering
    \includegraphics[width=\textwidth]{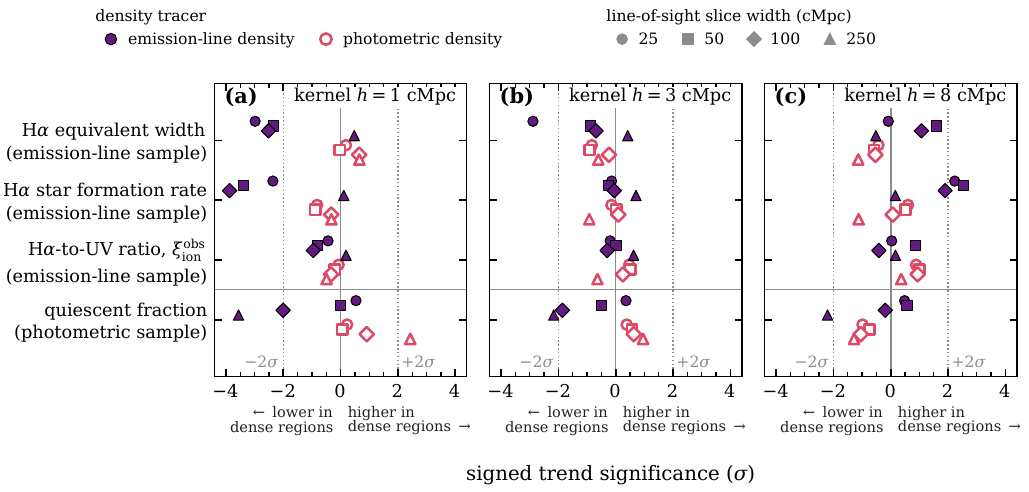}
    \caption{
    Dependence of galaxy properties on environment. Each symbol gives the significance of a Spearman correlation between a galaxy property and density. We estimate the significance by randomly reassigning property values within bins of redshift, luminosity and depth area (Appendix~\ref{app:pz}). Positive values indicate higher property values in denser regions. The top three rows are the \Ha\ equivalent width, the \Ha\ star formation rate and the \Ha-to-UV ratio $\xi_{\rm ion}^{\rm obs}$ of the emission-line sample, and the bottom row the quiescent fraction of the photometric sample at $1<z_{\rm phot}<1.85$. Filled purple symbols use the emission-line density and open pink symbols the photometric density, for the same target galaxies. Shapes mark the slice width, and the panels show three of the six kernels tested. The smoothing choices are correlated.
    }
    \label{fig:tracer}
\end{figure*}

The relation between star formation and environment depends on the tracer and on the smoothing scale (Figure~\ref{fig:tracer}). Consider the \Ha\ star formation rate in the 50~cMpc slices. With the emission-line density smoothed over 1~cMpc, galaxies in denser regions have lower star formation rates ($\sfrEmWOne\sigma$), whereas with the photometric density on the same scale the trend is weak ($\sfrPzWOne\sigma$). With emission-line tracers, the trend nearly disappears at 3~cMpc ($\sfrEmWThree\sigma$) and changes sign at 8~cMpc ($\sfrEmWEight\sigma$). The \Ha\ equivalent width behaves similarly. For the same photometric galaxies, in the 250~cMpc slices with densities smoothed over 1~cMpc, the quiescent fraction decreases with density when traced by emission-line galaxies ($-$\fqMaxAbs$\sigma$) and increases when traced by photometrically selected galaxies ($+$\fqPzWTwoFiftyOne$\sigma$). The observed \Ha-to-UV ratio deviates by at most \xiObsMaxAbs$\sigma$ with either density. The \trNSet\ combinations per property and tracer are correlated because they share galaxies and volumes, and we find no consistent relation between these properties and environment across the tracers and scales considered here.

Such tracer effects may contribute to the disagreement among published results at these redshifts. With COSMOS2020, the star formation rate decreases with density at $z<1.1$ and shows no significant correlation at $1.1<z<2$ \citep{taamoli_large-scale_2024}. In the CANDELS fields, the quiescent fraction rises with density up to $z\sim2.5$ \citep{chartab_large-scale_2020,gu_effect_2021}, whereas in COSMOS it depends on environment only at $z\lesssim1$ \citep{darvish_effects_2016}. Target selection matters as well: a UV selection misses passive galaxies \citep{chartab_latis_2025}, and an emission-line selection favors star-forming galaxies. Our two tracers differ both in the galaxies they include and in the precision of their redshifts, and redshift errors can wash out a trend, so the disagreement between them does not by itself rule out a physical effect of environment.

\subsection{The effect of field size} \label{sec:tracer_fov}

\begin{figure*}[!t]
    \centering
    \includegraphics[width=\textwidth]{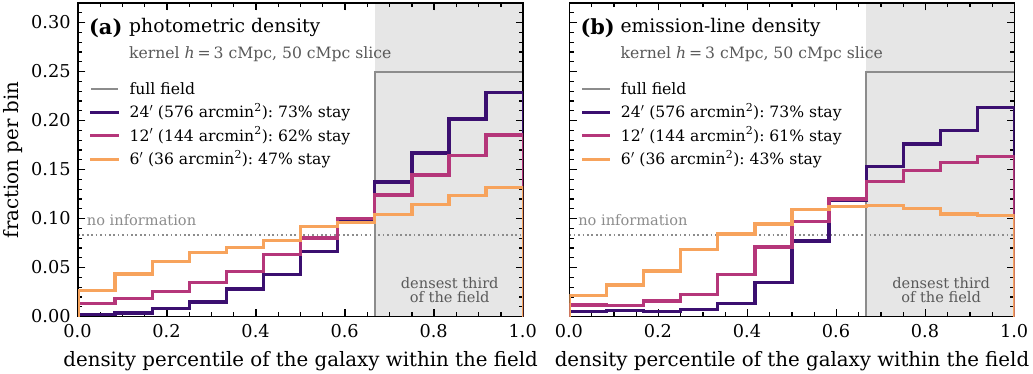}
    \caption{
    Where the galaxies in the densest third of the full Roman field fall when the density is measured in smaller fields. For each of these galaxies, the histograms show its density percentile among the galaxies of its own square, for squares of $6'$, $12'$ and $24'$ (36, 144 and 576~arcmin$^2$, or \fovSideSmall, \fovSideMid\ and \fovSideLarge~cMpc at $z=1.5$, non-overlapping squares with at least 150 photometric galaxies). The grey line is the full field. The shaded region is the densest third of each field, the dotted line the flat distribution expected if a small field carried no information on the full-field density, and the legend gives the fraction that stays in the densest third. Both panels use the photometric targets at $1<z_{\rm phot}<1.85$, and each tracer defines its own densest third. \textbf{(a)}: photometric density. \textbf{(b)}: emission-line density. Both use a 50~cMpc slice and a 3~cMpc kernel.
    }
    \label{fig:fov}
\end{figure*}

How wide a field is needed to identify the galaxies in the densest environments? Many studies of environment at cosmic noon, including most JWST studies, use fields of a few hundred arcmin$^2$ or less. We divide our field into squares of 6$'$, 12$'$ and 24$'$ on a side (36, 144 and 576~arcmin$^2$, or \fovSideSmall, \fovSideMid\ and \fovSideLarge~cMpc at $z=1.5$). A 36~arcmin$^2$ square is comparable to many JWST spectroscopic fields, such as SMILES \citep{alberts_smiles_2024,rieke_smiles_2024}, and a 144~arcmin$^2$ square to a single CANDELS field \citep{grogin_candels_2011,koekemoer_candels_2011}. In each square, we recompute both densities using only the tracers inside it, as a survey of that size would, and ask how many of the galaxies in the densest third of the full Roman field remain in the densest third of their own square.

Smaller fields change the environments assigned to individual galaxies (Figure~\ref{fig:fov}). For photometric densities smoothed over 3~cMpc, \fovStayThreeLargeP\% of the galaxies in the densest third of the full field remain in the densest third of their 576~arcmin$^2$ square, but only \fovStayThreeSmallP\% in 36~arcmin$^2$ squares (\fovNFieldSmall\ squares), where \fovFlipThreeSmallP\% fall into the least dense third. Without any information, each would be 33\%. The emission-line densities behave similarly, with \fovStayThreeLargeE\% and \fovStayThreeSmallE\%. With 1~cMpc smoothing the change is smaller (\fovStayOneSmallP\% remain in 36~arcmin$^2$ squares). A galaxy near the edge of a square loses the neighbors beyond it, so the assigned environments change most when the smoothing scale approaches the field size \citep{cooper_measuring_2005}. A field that captures a galaxy's immediate surroundings can still be too small to reveal its place in the larger structure. This test asks whether a smaller survey recognizes the same dense environments. We stress, however, that it does not set a universal minimum field size, and future surveys covering different environments are needed to test these effects further.

\section{Survey Depth and Prospects for the HLWAS} \label{sec:outlook}

\begin{figure}[!t]
    \centering
    \includegraphics[width=\columnwidth]{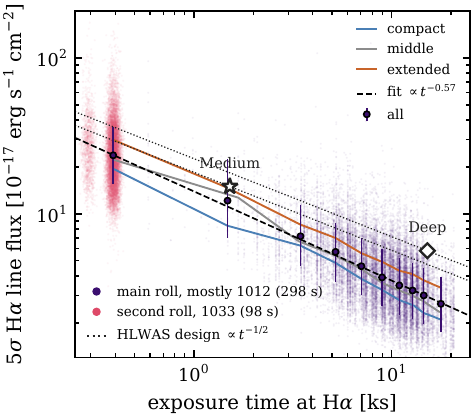}
    \caption{
    Formal $5\sigma$ \Ha\ line-flux limits of the emitters against the exposure time at \Ha. Faint points are the individual emitters (purple for the main roll and pink for the second roll). The two sets of points sample different exposure depths: the main roll, dominated by the \tExpGrism-s exposures of program \progMain, and the second roll, observed only in \tExpGrismShort-s exposures of program \progSecond. We show the median limits in exposure-time bins and for three equally populated groups ordered by galaxy size (compact in blue, middle in grey and extended in orange). The dashed line is a fit $\propto t^{-\depthAlpha}$. The star and diamond mark the HLWAS Medium- and Deep-tier design limits. At fixed exposure time, the limits spread with the line width and local background of each emitter (Appendix~\ref{sec:depth}), so many lie above the Deep-tier expectation.
    }
    \label{fig:depth}
\end{figure}

Figure~\ref{fig:depth} shows the \Ha\ line-flux sensitivity of these data. In the deep area, the formal $5\sigma$ \Ha\ line-flux limit is $\lineLimFiveSigMain\times10^{-17}$~\ergcms\ in \texpMainKs~ks. After scaling the errors by the factor measured from the scatter between the two roll angles, the limits extrapolated to the Medium- and Deep-tier exposure times are $\lineLimAtMediumPredScaled\times10^{-17}$ and $\lineLimAtDeepPredScaled\times10^{-17}$~\ergcms\ (Appendix~\ref{sec:depth}).

These results point to what reductions of the HLWAS grism data will need to address. Spectra taken at four roll angles, in two pairs, each with two roll angles about $10^{\circ}$ apart and the two pairs dispersed in nearly opposite directions, as planned for the Medium tier \citep{observations_time_allocation_committee_roman_2025,huang_multiprobe_2026}, should help separate overlapping spectra and distinguish the spatial and velocity structure of resolved galaxies, which the single or very close roll angles of these data cannot. Lines at the Medium-tier limit will have lower S/N in the survey than in these commissioning data (Section~\ref{sec:sci_lf}), so line identifications and their purity need to be tested at the survey depth. Accurate number counts will also require reliable contamination models, a well-calibrated line-flux scale, and imaging deep enough to include faint hosts in the extracted sample. A single commissioning field cannot settle these questions, but it shows where the largest uncertainties lie.

Testing the environmental trends of Section~\ref{sec:tracer} requires precise redshifts for star-forming galaxies, photometric redshifts for galaxies without strong lines, and survey volumes much larger than individual structures, which reduces cosmic variance. This combination of sparse spectroscopic and dense photometric samples has also been studied for environment measurements with Euclid \citep{cucciati_measuring_2016}. Where the HLWAS combines grism spectroscopy with multiband imaging, the same comparisons can test whether a trend persists across tracers and smoothing scales and whether it repeats across independent structures.

\section{Summary} \label{sec:summary}

We have used Roman WFI grism observations of \fieldJName, a representative commissioning field in the EDF-N, to study galaxies and the cosmic web at cosmic noon, and we release the automated photometric and emission-line catalogs of our \romanxyz\ reduction. The \areaDeg~deg$^{2}$ field contains \nSample\ robust emitters at $\zLo<z<\zHi$. For \zaccFrac\ of the matched robust emitters with \Ha\ or \OIII\ in the band, the grism redshifts agree with NIRSpec and DESI within $\zaccTol(1+z)$. The precision measured from all concordant robust emitters is $\sigma_{\rm NMAD}=\zaccSigma$ in $\Delta z/(1+z)$, or \zaccSigmaKms~km~s$^{-1}$. The three-dimensional map shows walls, recovered independently by DESI, and \nOverdens\ candidate overdensities for spectroscopic follow-up.

Above the HLWAS Medium-tier limit, the corrected \Ha+\NII\ counts at $0.9<z<1.8$ are \haCountsMediumEuclidRob\ for the robust selection and \haCountsMediumEuclidAll\ for all emitters per deg$^{2}$. On the measured flux scale, the robust counts lie below the \citet{pozzetti_modelling_2016} models and the all-emitter counts between them, and the all-emitter counts exceed the highest model if the line-flux deficit found in the artificial-source tests also applies to real galaxies. The sample includes multi-line star-forming galaxies, compact broad-line AGN, some of them LRD-like, and extended galaxies whose line maps the grism resolves.

The relation we infer between star formation and local density depends on which galaxies trace the cosmic web, the robust emitters with grism redshifts or galaxies with photometric redshifts, and on the scale we probe, and no galaxy property examined here, including the quiescent fraction, which only the photometric sample can measure, shows a dependence on density that both tracers support. Identifying the galaxies in the densest environments requires a wide field, particularly on scales of several comoving Mpc: in 36~arcmin$^{2}$ squares, only \fovStayThreeSmallP\% of the galaxies in the densest third of the full field remain in the densest third for photometric densities smoothed over 3~cMpc, against \fovStayThreeLargeP\% in 576~arcmin$^{2}$ squares.

Finally, we note that this work is based on a single field in the commissioning data, which does not represent the final science performance of the observatory but already shows the power of Roman grism data. The future Roman surveys, the Medium and Deep tiers of the HLWAS with Roman and Euclid imaging, will follow structures like the walls in \fieldJName\ into their less dense surroundings and compare galaxy populations across many independent regions of the cosmic web over more than 2,000~deg$^{2}$, enabling a wide range of extragalactic science.

\begin{acknowledgements}
Y.Z., E.E., C.N.A.W., and Z.M.\ acknowledge support from the NIRCam Science Team contract to the University of Arizona, NAS5-02105. Y.Z.\ is also supported by JWST Program \#6434. T.E., F.H.-P., E.K., Y.-H.H., E.M., and J.X.\ are supported by NASA Roman WFS 22-ROMAN22-0016. 
LCK acknowledges the support of a Royal Society University Research Fellowship (grant number URF$\backslash$R1$\backslash$251793). AJB acknowledges funding from the ``FirstGalaxies'' Advanced Grant from the European Research Council (ERC) under the European Union's Horizon 2020 research and innovation program (Grant agreement No.~789056).
We thank the Roman Project and the teams who planned, executed and processed the commissioning observations, the Roman Galaxy Redshift Survey Project Infrastructure Team for \texttt{roman\_disperser}, and the NEXUS team for the NIRSpec redshifts. This work is based on observations made with the NASA Nancy Grace Roman Space Telescope. Roman is supported by NASA's Science Mission Directorate. The data were obtained from the Mikulski Archive for Space Telescopes at the Space Telescope Science Institute, which is operated by the Association of Universities for Research in Astronomy, Inc., under NASA contract NAS5-26555 for Roman. These observations are associated with the Commissioning Program, PIDs 1012, 1013, 1015, 1028, 1033, 1034, 1042, and 1096.
This research used data obtained with the Dark Energy Spectroscopic Instrument (DESI). DESI construction and operations is managed by the Lawrence Berkeley National Laboratory. This material is based upon work supported by the U.S. Department of Energy, Office of Science, Office of High-Energy Physics, under Contract No. DE--AC02--05CH11231, and by the National Energy Research Scientific Computing Center, a DOE Office of Science User Facility under the same contract. Additional support for DESI was provided by the U.S. National Science Foundation (NSF), Division of Astronomical Sciences under Contract No. AST-0950945 to the NSF's National Optical-Infrared Astronomy Research Laboratory; the Science and Technology Facilities Council of the United Kingdom; the Gordon and Betty Moore Foundation; the Heising-Simons Foundation; the French Alternative Energies and Atomic Energy Commission (CEA); the National Council of Humanities, Science and Technology of Mexico (CONAHCYT); the Ministry of Science and Innovation of Spain (MICINN), and by the DESI Member Institutions: \url{www.desi.lbl.gov/collaborating-institutions}. The DESI collaboration is honored to be permitted to conduct scientific research on I'oligam Du'ag (Kitt Peak), a mountain with particular significance to the Tohono O'odham Nation. Any opinions, findings, and conclusions or recommendations expressed in this material are those of the author(s) and do not necessarily reflect the views of the U.S. National Science Foundation, the U.S. Department of Energy, or any of the listed funding agencies.

This work has made use of data from the European Space Agency (ESA) mission Euclid (\url{https://www.cosmos.esa.int/euclid}), processed by the Euclid Consortium (\url{https://www.euclid-ec.org/}).

This manuscript benefited from language editing with ChatGPT-6 Pro (OpenAI), and the development of \romanxyz\ was assisted by Claude Code with Claude Opus 5.5 (Anthropic). The authors have reviewed and verified the generated content presented in this paper.
We respectfully acknowledge the University of Arizona is on the land and territories of Indigenous peoples. Today, Arizona is home to 22 federally recognized tribes, with Tucson being home to the O'odham and the Yaqui. The university strives to build sustainable relationships with sovereign Native Nations and Indigenous communities through education offerings, partnerships, and community service.
\end{acknowledgements}

\vspace{5mm}
\facilities{Roman(WFI), Euclid, JWST(NIRSpec), Mayall(DESI)}
\software{
{\tt astropy} \citep{astropy_collaboration_astropy_2013,astropy_collaboration_astropy_2018,astropy_collaboration_astropy_2022},
{\tt EAZY} \citep{brammer_eazy_2008},
{\tt grizli} \citep{brammer_grizli_2019},
{\tt numpy} \citep{van_der_walt_numpy_2011},
{\tt photutils} \citep{bradley_astropyphotutils_2025},
{\tt roman\_disperser},
{\tt romancal} \citep{brett_graham_spacetelescoperomancal_2026},
{\tt scipy} \citep{virtanen_scipy_2020},
{\tt SEP} \citep{barbary_sep_2016},
{\tt STPSF} \citep{perrin_updated_2014}
}

\appendix

\section{Extraction and Measurement Details} \label{app:reduction}

This appendix describes the \romanxyz\ reduction (Section~\ref{sec:reduction_summary}) and its calibration. The reduction builds upon \texttt{nircam\_grism}\footnote{\url{https://github.com/fengwusun/nircam_grism}} \citep{sun_first_2023,sun_slitless_2025}. The code and models will be shared through \url{https://romanxyz.org} upon publication of this paper.

\subsection{Exposure coverage} \label{app:coverage}

\begin{figure*}[!t]
    \centering
    \includegraphics[width=\textwidth]{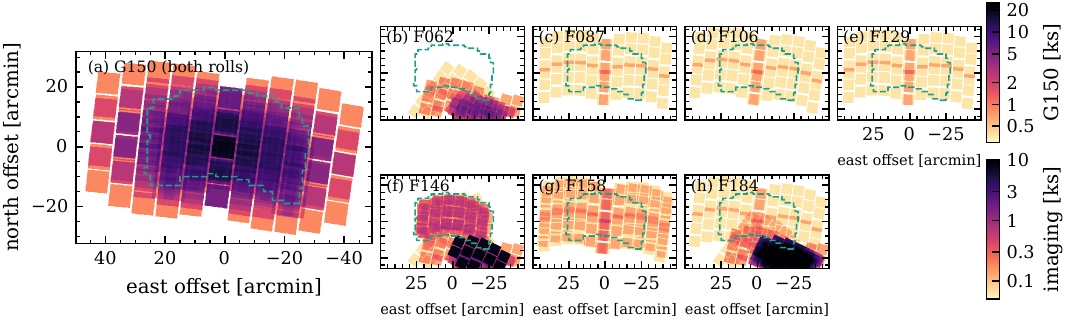}
    \caption{
    Exposure-time maps of the \fieldJName\ field, in offsets from the center of the grism footprint (east left). \textbf{(a)}: Total G150 exposure time at both roll angles. \textbf{(b)--(h)}: Exposure time of the direct images in each band, summed over all programs. The dashed outline marks the deep area, the $1'$ cells of the central F146 pointing of program \progSecond.
    }
    \label{fig:coverage}
\end{figure*}

Figure~\ref{fig:coverage} maps the exposure times of the grism and of the seven imaging bands, including the imaging of the other commissioning programs (Section~\ref{sec:obs_obs} and Table~\ref{tab:obs}). The grism exposure time rises from less than 1~ks at the edges of the mosaic to \covGrismMaxKs~ks in the central pointing, where the deep area lies.

\subsection{Reduction steps} \label{sec:extraction}

\begin{figure*}[!t]
    \centering
    \includegraphics[width=\textwidth]{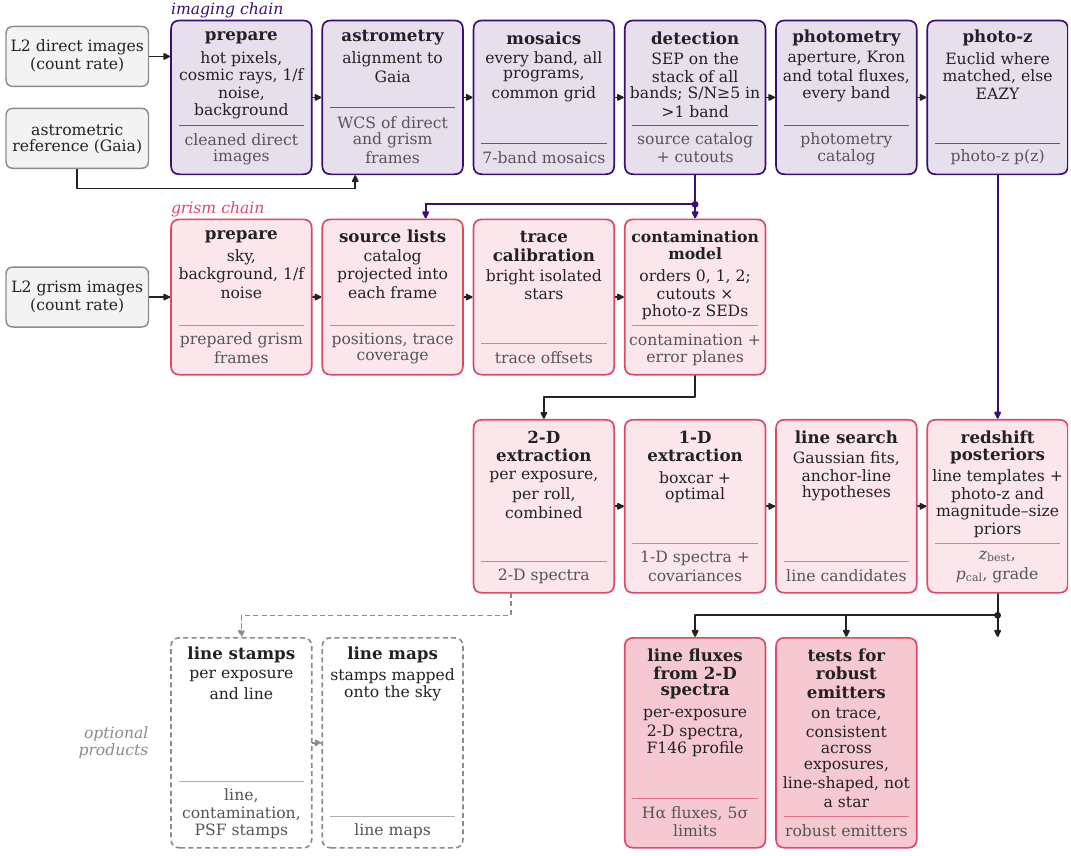}
    \caption{
    The \romanxyz\ reduction. Top: imaging steps, from the cleaned direct images to the mosaics, the source and photometric catalogs and the photometric redshifts. Middle: grism preparation, extraction, line search and redshifts. Bottom: line-flux measurements and the selection of the robust emitters (shaded), and optional products (dashed). Each box gives the step, its method and its products.
    }
    \label{fig:workflow}
\end{figure*}

\begin{figure*}[!t]
    \centering
    \includegraphics[width=\textwidth]{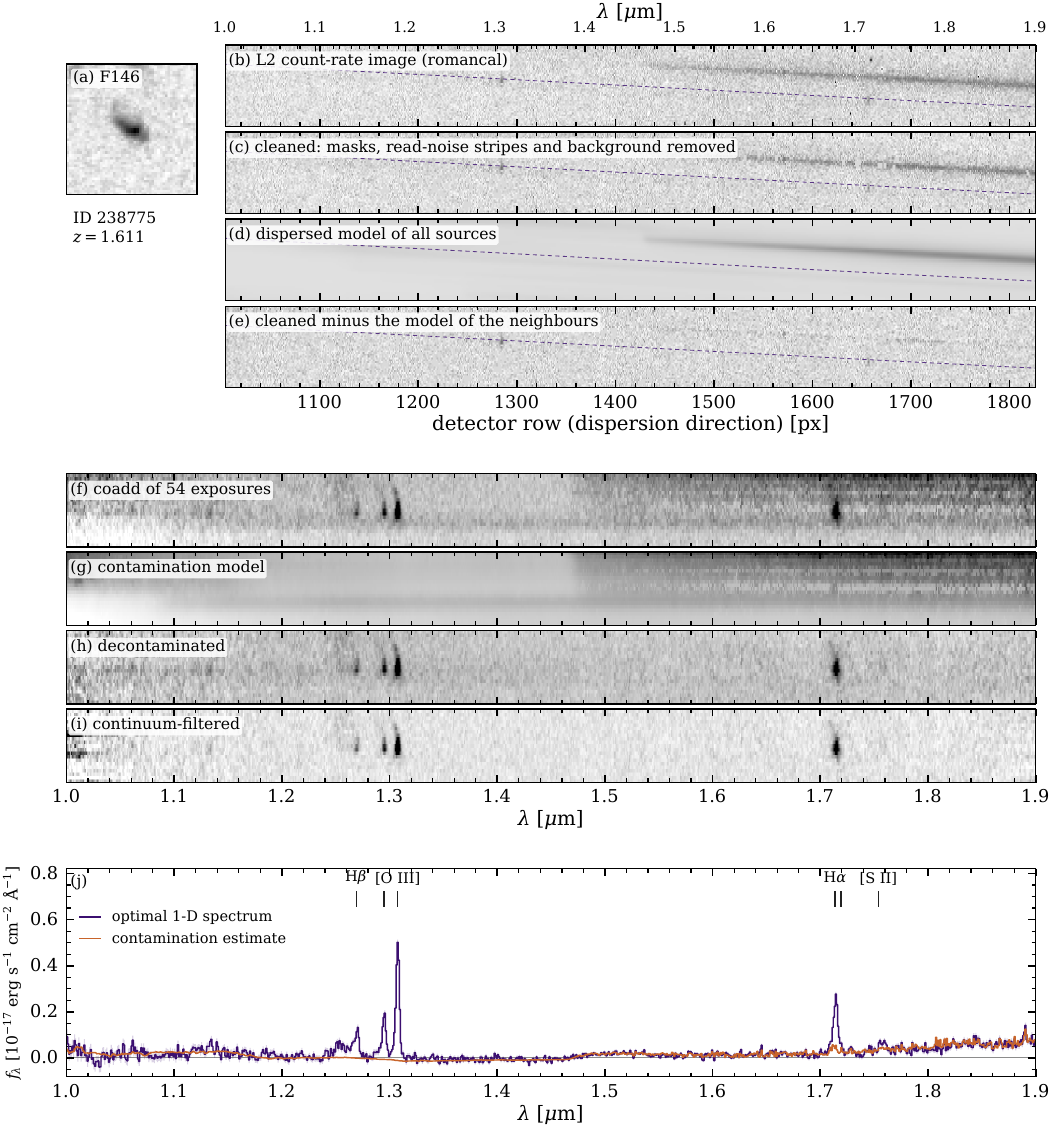}
    \caption{
    One galaxy through the \romanxyz\ reduction: ID~\walkID, an \OIII\ and \Ha\ emitter at $z=\walkZ$ with a Kron magnitude of \walkMag. \textbf{(a)}: F146 image. \textbf{(b)--(e)}: A strip of one grism exposure (detector SCA\walkSCA) around the first-order trace of the galaxy (dashed), with the dispersion horizontal: (b) the \texttt{romancal} L2 count-rate image, (c) after masking hot pixels and artifacts and removing the correlated read noise and the background, (d) the dispersed model of all sources and (e) panel (c) minus the model of the neighbors. \textbf{(f)--(i)}: The 2-D spectrum resampled to a common wavelength grid and coadded over \walkNExp\ exposures: (f) the coadd, (g) its contamination model, (h) the decontaminated spectrum and (i) the same after the continuum filter. \textbf{(j)}: Optimal 1-D spectrum and contamination estimate, with the lines at $z=\walkZ$ marked.
    }
    \label{fig:walkthrough}
\end{figure*}

Figure~\ref{fig:workflow} outlines the reduction steps, and Figure~\ref{fig:walkthrough} shows their effect on the exposures of one galaxy from the flight data. The \texttt{romancal} TweakReg step aligns each L2 image to Gaia DR3 \citep{gaia_collaboration_gaia_2023}, and Roman and Euclid Q1 positions of bright point sources differ by \astromEucNmadMas~mas (NMAD) per coordinate. We mask residual cosmic-ray spikes and localized detector artifacts (e.g., hot pixels), remove the correlated read noise of each readout channel, and subtract a second-order background model per detector with the sources masked. The north-up mosaics of each band are built with bilinear resampling and inverse-variance weights on a common grid, and exposures of a band from different programs are combined with inverse-variance weights. We detect sources with SEP \citep{barbary_sep_2016} on the inverse-variance weighted stack of all bands, after a Gaussian filter of \detKernelFwhm~pixels FWHM, at \detThreshSigma$\sigma$ over at least \detMinArea\ pixels, deblending with \deblendNthresh\ thresholds and a contrast of \deblendCont. Centroids are windowed centroids on the stack, and the Kron apertures and half-light radii come from the stack with the neighbors masked. A source is confirmed when its Kron S/N on the stack is at least \confirmSnr\ and it is significant in more than one band. Sources significant in a single band are mostly detector artifacts or line-only knots. Each grism exposure receives the astrometry of its direct image, and a median sky and a background model are subtracted.

We fit the trace and wavelength model to \nModelStars\ isolated stars in the \fieldJName\ field. The starting model is \texttt{roman\_disperser}, developed by the Roman Galaxy Redshift Survey Project Infrastructure Team,\footnote{\url{https://github.com/roman-grs-pit/roman_disperser}} using data deliveries \texttt{optical-model-v0.8} and \texttt{sensitivities-v1}. We keep its functional form and refit, for each detector, the low-order terms of the trace position as a function of focal-plane position (polynomial terms up to second order across and along the dispersion), leaving the dispersion and curvature terms at their pre-flight values. We also fit a constant offset for each exposure and detector to account for pointing differences. The median residuals across and along the dispersion decrease from \traceMedDxPre\ and \traceMedDyPre~pixels for the pre-flight model to \traceMedDxProd\ and \traceMedDyProd~pixels after fitting. The robust scatter per detector is \traceScatDxLo--\traceScatDxHi\ and \traceScatDyLo--\traceScatDyHi~pixels, respectively. One dispersion pixel corresponds to about 10~\AA, or $\Delta z/(1+z)\approx0.0008$ at $1.4\um$. The fitted model also locates the zeroth orders on \nOrderZeroSCA\ of the 18 detectors (too few zeroth orders fall on the remaining detector, SCA16, to test the model). These compact images can otherwise be mistaken for emission lines.

We model each grism frame by dispersing every confirmed source brighter than $m_{\directFilter}=27$ in orders 0, 1 and 2. As in \texttt{grizli} \citep{brammer_grizli_2019}, each source's spatial profile is its own direct-image cutout. Each source is normalized to its total F146 flux, or to the nearest band with a measurement, and its spectrum is the best-fitting template at its photometric redshift, fitted to its total fluxes in the other bands. For sources brighter than 24~mag, we refine this spectrum with a low-order polynomial fitted to the grism data, and for sources brighter than 23~mag we add the light outside the cutout from an empirical PSF profile and a S\'ersic model. Each source model carries a fractional uncertainty from its photometry and spectral shape, propagated as a systematic error. We do not subtract the contamination. The 2-D spectra, the contamination model and its uncertainty are kept as separate planes.

For each source and exposure, a cutout of $\pm10$ pixels about the trace is flux-calibrated, and the variance and the covariance of adjacent pixels are propagated through every resampling. We make a continuum-filtered plane with a running median along the trace, after finding the emission lines in the stack of all exposures and replacing them by interpolation in each exposure, so that the median does not remove part of the line flux. We coadd the cutouts with inverse-variance weights both within each dispersion direction and over all exposures. The separate coadds preserve the velocity information of resolved sources. From the coadds we extract boxcar and optimal \citep{horne_optimal_1986} 1-D spectra with the covariance of adjacent wavelength bins. Per-exposure cutouts keep their native sampling and the Jacobians that a forward model needs.

\subsection{Lines and redshifts} \label{sec:lineid} \label{sec:zsearch}

For each emission line with S/N~$\geq5$ in the continuum-filtered optimal spectrum, we test identifications as \Ha, \OIII\,$\lambda5008$, \OII\ and \Hb, each with its partner lines. For each line we record its contamination share, the fraction of the local continuum that the contamination model attributes to neighbors, and flags for stellar halos, ghosts, zeroth orders (including those of sources outside the imaging, from Euclid and Legacy Survey catalogs), lines seen on a single detector, and lines that coincide with a compact blob of the contamination model. We also test whether the line sits on its source's trace: a Gaussian fit across the continuum-filtered 2-D coadd must be centered within the larger of \ontraceMaxDy\ pixels and half the source's width, and its width must be 0.3--3 times that of the source. A line is \emph{clean} when its contamination share is below 0.3, its FWHM below 100~\AA, and the exposures of its source agree on its strongest line.

We obtain redshift posteriors by fitting emission-line templates with line ratios bounded by atomic physics, following the line-template approach used in SAPPHIRES \citep{sun_slitless_2025}. The redshift we use, $z_{\rm best}$, is the best mode after we add two terms: the photometric redshift, and a prior on redshift given the detection magnitude and size, the mean photometric-redshift distribution of the field galaxies in the same magnitude and size bin. The photometric redshift is the Euclid Q1 or DR1 photometric redshift \citep{euclid_collaboration_euclid_2026-1,euclid_collaboration_euclid_2026-5,euclid_collaboration_euclid_2026-4} where the source has a Euclid counterpart, and otherwise an EAZY fit \citep{brammer_eazy_2008} to the Roman, HSC, Euclid and, where available, NEXUS NIRCam photometry. If the best mode leaves a clean, on-trace line at S/N~$\geq\zbestRequireSnr$ unexplained, or if there is no mode, we use the line-search redshift (\nZbestRequired\ and \nZbestFallback\ of \nZbest\ sources). The uncalibrated mode probabilities are overconfident in the flight data: only \pCalNine\ of the redshifts with $p_{\rm best}=0.9$ are correct, because the templates were tuned on simulations without contamination residuals. Isotonic regression on \nZbestCalib\ NIRSpec matches maps the mode probability to $p_{\rm cal}$. Grade A requires $p_{\rm cal}\geq0.8$ and at least three exposures, and grade B $p_{\rm cal}\geq0.5$, both with a contamination share $\leq0.3$. Redshifts whose posterior has conflicting modes, single-line \OII\ identifications at $z>3$, and those whose strongest line is flagged as a zeroth order, a single-detector feature or a contamination blob are grade C, as are all other redshifts.

The search for compact broad-line emitters (Section~\ref{sec:agn}) starts from on-trace lines with intrinsic FWHM of 1000--5000~km~s$^{-1}$ at S/N~$\geq15$ that appear in both halves of the exposures. We fit the decontaminated optimal spectrum around \Ha\ with narrow \Ha, \NII\ and \SII\ lines, a linear continuum and an optional broad \Ha\ component, and keep the broad component when it improves $\chi^2$ by at least 25 and has an intrinsic FWHM of at least 1200~km~s$^{-1}$. Of the broad-line candidates, \nCBEBroadBalmer\ have a broad Balmer component, and \nCBETierOneAll\ of them are compact (a flux radius at most 1.5 times that of the PSF, or a point-like core), round (axis ratio $b/a\geq0.6$) and isolated (no neighbor within $1\farcs5$ that is less than 1.5~mag fainter in F146).

\subsection{Calibration and depth} \label{sec:fluxcal} \label{sec:depth}

We calibrate the grism fluxes with the in-flight G150 sensitivity measured from the CALSPEC standards \citep{bohlin_techniques_2014,bohlin_new_2020} GRW+70~5824 and AGK+81~266 (program~1013), observed on \fluxCalEpoch, close in time to the science exposures.
The in-flight sensitivity is about \fluxCalPct\% higher than the pre-flight curve. We take the uncertainty of the flux scale to be \fluxCalErrCal\% from the calibration and \fluxCalErrEpoch\% from throughput changes between epochs.

We check this scale with synthetic F158 photometry of \fluxFlightNClean\ isolated sources, extracted with the same in-flight sensitivity in an earlier version of the reduction, against the \texttt{romancal} \romancalVersion\ images. The decontaminated optimal spectra recover \fluxFlightPointRatio\ of the total point-source flux (robust scatter \fluxFlightPointScatter~mag) and \fluxFlightExtRatio\ of the extended-source flux within $r=\fluxFlightApSmall$\arcsec. This tests the 1-D response and aperture normalization.

The science measurements use several line-flux estimates. For the \Ha\ counts and line-flux limits, we apply a matched filter to each exposure's continuum-filtered 2-D spectrum: a model whose spatial profile comes from F146, or from F158, F184 or F106 outside the F146 area, and whose spectral profile is Gaussian. The normalization of this model gives the line flux. These fluxes are \lfFluxScale\ times the 1-D fluxes. For \OIII\ counts, we multiply the 1-D line flux by \lfFluxScale\ to place it on this scale (Section~\ref{sec:sci_lf}). \Ha/UV, equivalent widths and oxygen-line ratios use Gaussian fits at the galaxy redshift to the continuum-filtered optimal 1-D spectra (Sections~\ref{sec:ion_xi} and \ref{sec:ion_density}), with the Gaussian width fixed to the spectral resolution combined with the galaxy size along the dispersion direction. These fits treat \Ha+\NII\ as one template with \NII/\Ha\ fixed to the WISP ratio, and the \Ha/UV fluxes are multiplied by \lfFluxScale. Balmer decrements use catalog window sums, and broad-line measurements use fits with a linear continuum to the decontaminated spectra (Section~\ref{sec:agn}).

The tests with artificial sources (Appendix~\ref{sec:selection}) recover \lfRhoHa\ of the input \Ha+\NII\ flux and \lfRhoOIII\ of the input \OIII\ flux in the matched-filter measurement. The \OIII\ recovery decreases from \injRhoOCompact\ for flux radii below 1.3~pixels to \injRhoOExt\ above 3~pixels, suggesting sensitivity to the source's spatial profile. The \Ha+\NII\ recovery is \injRhoHaCompact\ for compact sources. It does not change with the injected \NII/\Ha, while the ratio to the \Ha\ flux alone rises with it, so the matched filter measures the blend. Most of the loss is already present in the optimal 1-D spectra, and the isolated \OIII$\lambda5008$ line loses a similar fraction there, so the deficit does not depend on the line. Its origin remains unresolved, and we apply no correction.

Euclid observed the field in its first quick data release (Q1), at the depth of the Euclid Wide Survey \citep{euclid_collaboration_euclid_2026-1}. Of the \eucNRoman\ robust \Ha\ emitters at $0.9<z<1.8$, \eucNMatch\ have a Euclid counterpart within \eucMatchArcsec\arcsec\ with a spectroscopic redshift. Only \eucNGood\ pass the Euclid Q1 spectroscopic quality selection \citep{euclid_collaboration_euclid_2026-2}, which requires an \Ha\ flux above $2\times10^{-16}$~\ergcms. Of these, \eucAgreePct\% agree with our redshifts within $|\Delta z|/(1+z)<0.01$, with a median offset of \eucDzMed\ and a scatter of \eucDzNmad. For the \eucNFlux\ with Euclid \Ha\ S/N~$>5$, our matched-filter fluxes are \eucFluxRatioMF$\pm$\eucFluxRatioMFErr\ times the Euclid \Ha+\NII\ fluxes and our 1-D fluxes \eucFluxRatioOneD$\pm$\eucFluxRatioOneDErr\ times. At these bright fluxes, the ratio to the Euclid fluxes lies between unity and the \lfRhoHa\ recovery fraction of the artificial-source tests, so this comparison can neither confirm nor exclude the same deficit in the real lines.

Repeated measurements provide an independent check on the line errors. For \nRepeatLines\ robust lines measured at both roll angles, the second-roll flux is lower by a median factor of \repeatMedian\ (robust scatter \repeatScatter), because one of the four short second-roll exposures, whose trace offset could not be calibrated in flight, recovers only about a third of the line flux. The other short exposures agree with the main roll within 5\%, and the second roll carries only about 2\% of the weight of a typical line, so the released line fluxes are lowered by less than 1\%. Normalized by their formal errors, these differences have a robust width of \repeatPull, including this systematic, and this excess sets the systematic term in the exposure-consistency test. When a neighbor within about 10\arcsec\ is 5--10 times brighter than the target, the residual contamination reaches \contamResidFlight\ of the neighbor's flux and produces most false line candidates.

The matched filter also gives the $5\sigma$ line-flux limit of every \Ha\ emitter, which falls as $t^{-\depthAlpha}$ with exposure time (Figure~\ref{fig:depth}). At fixed exposure time, broader lines and higher backgrounds, from the sky and from the dispersed light of neighbors, raise the limit, which produces the large spread of the individual limits around the Deep-tier expectation. The fit predicts $\lineLimAtMediumPred\times10^{-17}$ and $\lineLimAtDeepPred\times10^{-17}$~\ergcms\ at the exposure times of the HLWAS Medium and Deep tiers, against design limits of $\lineLimMediumHlwas\times10^{-17}$ and $\lineLimDeepHlwas\times10^{-17}$~\ergcms\ for a source with a $0\farcs3$ half-light radius in the 2025 survey definition \citep{observations_time_allocation_committee_roman_2025}. These limits use the formal errors. Faint lines measured at the two roll angles differ by \pullSecondMain\ times their combined formal errors. With the errors scaled by this factor, the predictions become $\lineLimAtMediumPredScaled\times10^{-17}$ and $\lineLimAtDeepPredScaled\times10^{-17}$~\ergcms, shallower than the Medium design limit and close to the Deep one. The main roll angle also used 298-s exposures, longer than the 190-s exposures of the survey.

\subsection{Line stamps and kinematic measurements} \label{app:kin}

For every target with a redshift, \romanxyz\ can extract $51\times51$-pixel cutouts on the original detector pixel grid around each emission line in each exposure, with the contamination and continuum models, the grism PSF and the coordinate transformation between sky position and detector pixels. These are the inputs of kinematic forward models. We build the line maps of Section~\ref{sec:sci_kin} by mapping each exposure's continuum- and contamination-subtracted stamp onto a north-up grid, as in \texttt{grizli}.

We measure the candidate velocity gradient of Figure~\ref{fig:kinematics}g--i in each detector column with line S/N~$\geq\kinRotSNRMin$, where we fit the center of the line along the dispersion. The amplitude is half the difference between the median line centers more than two pixels on either side of the galaxy center. To estimate the shift caused by the galaxy's light distribution, we measure the center of the F146 image along the dispersion in each column of the stamp frame and convert it to velocity. This correction assumes that \Ha\ follows the F146 light along the dispersion. The \kinRotNcol\ measured columns extend to \kinRotExtent\arcsec\ from the center. For ID~\kinExOneID, the F146 term ranges from $\kinRotMorphMin$ to $+\kinRotMorphMax$~km~s$^{-1}$ in individual columns but shifts both sides in the same sense, so its half-amplitude is only $\pm\kinRotMorphAmp$~km~s$^{-1}$. The raw, F146-shift and corrected amplitudes are medians over the outer columns, so they cannot be added.

For the forecast of Section~\ref{sec:sci_kin}, we scale the matched-filter S/N of each of the \klN\ \Ha\ and \OIII\ candidates from its own exposure time (median \klTexpMedKs~ks) to the grism exposure of each tier, using the growth of the line S/N as $t^{\depthAlpha}$ at fixed flux (Appendix~\ref{sec:depth}). The Medium tier (\tGrismMediumKs~ks) would give \klTotMed\ extended line emitters that pass these cuts over its \igmTierMedArea~deg$^{2}$, while the Deep tier (\tGrismDeepKs~ks) would contain at least \klTotDeep\ such sources over \igmTierDeepArea~deg$^{2}$. The Deep numbers are lower limits, because our list was selected at S/N~$\geq\kinSNRMin$ at the commissioning depth.

\section{Selection and Density Methods} \label{app:density}

\subsection{Selection and completeness} \label{sec:selection}

We correct the number counts of Section~\ref{sec:sci_lf} by assigning each emitter a weight $w=P/(CH)$. Here $P$ is the redshift purity estimated from the NIRSpec and DESI reference samples, $C$ is the recovery fraction measured from artificial galaxies injected into the grism frames, and $H$ is the probability that a cataloged host meets the extraction cut.

We estimate $P$ separately for each sample using the emitters with reference redshifts. A logistic fit gives the probability that a redshift agrees within $\zTol(1+z)$ as a function of line S/N, F146 magnitude, an equivalent-width proxy ($\log F+0.4\,m_{\rm F146}$), and the line-quality flags. For \Ha, \lfPurHaAllRef\ all-sample emitters and \lfPurHaRobRef\ robust emitters agree with their reference redshifts. The mean fitted purities are \lfPurHaAllMean\ for the all-emitter sample and \lfPurHaRobMean\ for the robust sample. Among sources brighter than F146~$=20$, the mean purity is only \lfPurHaAllBright, as continuum structure in bright low-redshift galaxies can mimic lines. The corresponding \OIII\ purities are \lfPurOIIIAllMean\ and \lfPurOIIIRobMean. These estimates use the same reference galaxies as the redshift comparison in Section~\ref{sec:zperf}, and the purity of hosts fainter than the reference sample is extrapolated.

We measure $C$ by injecting 800 model galaxies into the grism frames of the deep area and 1,200 into those of the outer area, reducing them with the same pipeline and applying the same selection as for the observations. The models are exponential disks or point sources with continua drawn from robust emitters and star-forming emission lines with log-normal line ratios. Of the injected galaxies that pass the catalog cut, \lfInjNHa\ have \Ha\ and \lfInjNOIII\ have \OIII\ in the band. We define $C$ as the fraction recovered in a given sample with the correct redshift, as a function of measured line flux and source flux radius. In each redshift bin it follows $C=c_{\rm max}/[1+(F_{50}\,(r/2\,{\rm px})^{\alpha}/F)^{k}]$, with $F$ the measured line flux and $r$ the catalog flux radius. For the all-emitter \Ha\ sample at $1.0<z<1.5$, $c_{\rm max}=\lfCMaxAll$ and $F_{50}=\lfCFFiftyHa\times10^{-16}$~\ergcms\ at $r=2$~px, rising as $r^{\lfCAlphaHa}$, and the robust sample reaches $c_{\rm max}=\lfCMaxRob$. We evaluate $C$ at the measured flux and size of each emitter, so the size distribution of the injections does not enter. This completeness model applies to lines narrower than 100~\AA\ on the continua of robust emitters, as injected.

The completeness correction uses the measured line-flux scale. The injected lines are recovered with \lfRhoHa\ of their \Ha+\NII\ flux and \lfRhoOIII\ of their \OIII\ flux (Appendix~\ref{sec:fluxcal}). We therefore assign every injection, whether recovered or not, a flux equal to its input flux times the median recovery fraction in its size bin. The injections do not reproduce the additional exposure-to-exposure scatter of real lines, so we measure from real lines the fraction that passes the exposure-consistency test. For the \lfExpHaN\ all-sample \Ha\ emitters with an agreeing reference redshift, this fraction is \lfExpHaLo\ at a line flux of $10^{-16}$~\ergcms\ and \lfExpHaHi\ at $5\times10^{-16}$~\ergcms. With the systematic term the rate falls only mildly with flux, and we mark the robust bins where it drops below 0.8 times its value at $10^{-16}$~\ergcms.

We account separately for the extraction cut through the host probability $H$. Spectra are extracted only for catalog sources with detection S/N~$\geq\lfHostSNR$, and $C$ includes only injections that pass this cut. We measure $H$ as a function of F146 magnitude and flux radius using the catalog of confirmed sources (Appendix~\ref{sec:extraction}). Averaged over size, it is \lfHostPTwentyTwo\ at F146~$=22$, \lfHostPTwentyThree\ at 23, and zero beyond \lfHostMlim. The median host weight $1/H$ for the \Ha\ emitters is \lfHostWHa, with the largest correction for the faintest lines. Neither $C$ nor $H$ accounts for galaxies absent from the imaging catalog, so the corrected counts apply to emitters whose hosts are in the imaging catalog.

We restrict the contributing area to regions where the completeness correction can be measured. Weighting the detected emitters cannot recover a part of a bin's volume where $C\approx0$, such as the far end of its redshift interval or the shallower outer area. We use the deep area above the flux at which $C=\lfCntCmin\,c_{\rm max}$ and the shallower outer area above $C=\lfCntCsolid\,c_{\rm max}$, for a source of radius $r=2$~px. For all \Ha\ emitters at $0.9<z<1.8$, these limits are $\lfFlimCAllDeep\times10^{-16}$~\ergcms\ in the deep area and $\lfFlimCAllOuter\times10^{-16}$~\ergcms\ in the outer area, and the corresponding robust-sample limits are $\lfFlimCRobDeep$ and $\lfFlimCRobOuter\times10^{-16}$~\ergcms. Between the two limits, only the deep area contributes to the counts. In the deep area below $C=\lfCntCsolid\,c_{\rm max}$, at $\lfFlimCAllDeep$--$\lfFlimCSolidAllDeep\times10^{-16}$~\ergcms\ for all emitters and $\lfFlimCRobDeep$--$\lfFlimCSolidRobDeep\times10^{-16}$~\ergcms\ for the robust sample, the completeness corrections approach a factor of two and Figure~\ref{fig:lf} draws the counts faded. Below the deep limit, we give observed purity-weighted counts of the deep area without a completeness correction.

\subsection{The \Ha-to-UV sample} \label{app:density_est}

Requiring two detected lines makes each redshift of the \Ha-to-UV sample (Section~\ref{sec:ion_xi}) secure but removes most of the emitters with UV photometry. The merged catalog of the Euclid Q1 release provides ground-based CFHT $u$ and $r$ and Subaru HSC $g$ photometry measured using the Euclid VIS images as morphological priors, which separates neighbors blended in the ground-based images. We fit a power law $f_\lambda\propto\lambda^\beta$ to the $u$, $g$ and $r$ fluxes with S/N~$\geq3$ at rest-frame wavelengths below \xiBetaLmax~\AA\ and evaluate it at 1500~\AA. We require the $u$ band, which samples rest-frame \xiLamLo--\xiLamHi~\AA\ (16th--84th percentiles) and reaches $u=\xiUDepth$ at $5\sigma$. To identify mismatched photometry, we compare each galaxy's Euclid $Y$ flux with its Roman F106 flux and drop galaxies whose ratio differs from the median by more than \xiMismatchDex~dex. The UV luminosities change little with HSC photometry from HEROES \citep{taylor_heroes_2023} in place of the Euclid merged catalog. The attenuation correction uses the \citet{calzetti_dust_2000} curve, UV attenuation inferred from $\beta$ \citep{meurer_dust_1999}, and a nebular color excess 1/0.44 times the stellar value. We do not extrapolate this relation beyond $\beta=0$, so galaxies with $\beta>0$ (\xiNBetaPos\ in this sample) have no corrected value.

\subsection{Photometric redshifts and tracer densities} \label{app:pz}

The photometric redshift of each galaxy is the median of the Euclid photometric-redshift posterior \citep{euclid_collaboration_euclid_2026-4} when the galaxy has a Euclid counterpart within 0\farcs3 in the DR1 deep \citep{euclid_collaboration_euclid_2026-5} or Q1 \citep{euclid_collaboration_euclid_2026-1} catalogs (\pzNEuclidPct\% of the catalog), with a split-normal probability distribution from its 70\% interval. For the other galaxies, we fit each EAZY \texttt{blue\_sfhz\_13} template \citep{brammer_eazy_2008} in turn, with IGM absorption, the EAZY template error function, a 5\% error floor, one amplitude per instrument and an $H$-band magnitude prior, to the total Roman fluxes in seven bands, Subaru HSC $g$, $r$, $i$, $z$ and $y$ from HEROES \citep{taylor_heroes_2023}, the Euclid $Y_E$, $J_E$ and $H_E$ template fits and, where available, JWST/NIRCam photometry, with zero-point offsets calibrated on a training half of the robust grism emitters. For the reference galaxies, the adopted photometric redshifts are more accurate than our fit alone. For the same \pzNValCommon\ galaxies, the adopted photometric redshifts, mostly from Euclid, have $\sigma_{\rm NMAD}=\pzSigma$ and \pzOutPct\% outliers, and our fit has $\sigma_{\rm NMAD}=\pzSigmaOld$ and \pzOutPctOld\% outliers. We remove stars with a Euclid photometric class of star at $H<22.5$. Rest-frame $U$, $V$ and $J$ fluxes come from a nonnegative template combination at a fixed redshift (the spectroscopic or robust grism redshift where available, else the photometric redshift) fitted to the Roman, Legacy Surveys DR10 \citep{dey_overview_2019} and Euclid photometry without F146, and quiescent galaxies satisfy the \citet{williams_detection_2009} criteria for $1<z<2$.

To compare galaxies with similar selection, we group them in bins of redshift, luminosity and depth area (deep or outer), because the properties, the selection and, across the boundary of the deep area, the density contrast change with them (Spearman $|\rho|$ up to \densRhoResidMax\ between $1+\delta$ and the number of exposures). The luminosity is the absolute F184 magnitude for the emission-line targets, a proxy for stellar mass, and the rest-frame $J$ luminosity for the photometric targets. The rank tests of the emission-line properties also match the local line-flux limit. We exclude emission-line targets within \envEdge$'$ of the footprint edge and the broad-line AGN, which remain tracers. The signed significance is the Spearman correlation between property and density minus the mean of the correlations after \trNPerm\ random reassignments of the property within the bins, divided by their standard deviation. For each density, slice centers are spaced by one fifth of the slice width $W$ (at least 5~cMpc), and the reference window along the line of sight is a Gaussian with $\sigma=\max(150,\,3W)$~cMpc. Each galaxy is assigned the density of the slice centered nearest its redshift, with its own weight removed. The emission-line density uses the \nSample\ robust emitters with sharp slice edges. The \pzNTracer\ photometric tracers are those of the 25 and 50~cMpc slices, and the wider reference windows of the broader slices admit more. The test of field size uses a 50~cMpc slice and kernels of 1 and 3~cMpc, non-overlapping squares, and at least 150 photometric galaxies with a density per square.

\bibliography{references}
\bibliographystyle{aasjournalv7}

\end{document}

%% file: numbers.tex
\newcommand{\nSpectra}{300,023}

\newcommand{\nCand}{155,778}
\newcommand{\nClean}{35,454}
\newcommand{\nSample}{8,408}

\newcommand{\nStarVeto}{515}

\newcommand{\zLo}{0.5}
\newcommand{\zHi}{4.0}
\newcommand{\zMedian}{1.37}
\newcommand{\nHa}{5,412}
\newcommand{\nOIII}{2,656}
\newcommand{\nOII}{287}
\newcommand{\nHb}{53}

\newcommand{\fracMultiLinePost}{58\%}

\newcommand{\zRangeHa}{0.59\mbox{--}1.86}

\newcommand{\zRangeOIII}{1.09\mbox{--}2.74}

\newcommand{\zRangeOII}{1.80\mbox{--}3.94}

\newcommand{\zRangeHb}{1.19\mbox{--}2.72}

\newcommand{\nOIIIHaPairs}{1,792}

\newcommand{\nGradeA}{17,815}
\newcommand{\nGradeB}{5,030}

\newcommand{\surfaceDensity}{7,710}
\newcommand{\nRepeatLines}{147}
\newcommand{\repeatMedian}{0.86}
\newcommand{\repeatScatter}{0.20}
\newcommand{\repeatPull}{2.4}

\newcommand{\traceMedDxPre}{37}
\newcommand{\traceMedDyPre}{141}

\newcommand{\traceMedDxProd}{0.13}
\newcommand{\traceMedDyProd}{0.79}

\newcommand{\traceScatDxLo}{0.17}
\newcommand{\traceScatDxHi}{0.26}
\newcommand{\traceScatDyLo}{0.9}
\newcommand{\traceScatDyHi}{1.6}

\newcommand{\nModelStars}{2,414}

\newcommand{\tExpGrism}{298}
\newcommand{\tExpGrismShort}{98}

\newcommand{\nExpRollMain}{74}
\newcommand{\rollMain}{$-127^{\circ}$}
\newcommand{\nExpRollSecond}{4}
\newcommand{\rollSecond}{$-120^{\circ}$}

\newcommand{\directFilter}{F146}

\newcommand{\directSNRmin}{10}
\newcommand{\minCoverage}{30\%}
\newcommand{\areaDeg}{1.09}

\newcommand{\areaGrismDeg}{1.11}
\newcommand{\dispersionApx}{10.5}
\newcommand{\nDirectSources}{696,347}

\newcommand{\nRepeatConfirmed}{491,483}

\newcommand{\nExpPerSourceMedian}{18}
\newcommand{\nExpPerSourceMax}{78}

\newcommand{\areaDeep}{0.42}
\newcommand{\areaOuter}{0.67}

\newcommand{\nExpDeepMedian}{36}
\newcommand{\nExpOuterMedian}{6}
\newcommand{\tGrismDeepAreaKs}{9.1}
\newcommand{\tGrismOuterAreaKs}{1.8}

\newcommand{\obsTableRows}{%
G150 & 1012 & $-127$ & 298 & 66 & 1188 & 2026-10-30 \\
G150 & 1033 & $-127$ & 98 & 8 & 144 & 2026-10-30 \\
G150 & 1033 & $-120$ & 98 & 4 & 72 & 2026-10-14--10-18 \\
F062 & 1042 & --- & 66 & 37 & 271 & 2026-10-24--12-06 \\
F087 & 1015 & --- & 66 & 4 & 72 & 2026-10-25 \\
F106 & 1012 & $-127$ & 66 & 4 & 72 & 2026-10-30 \\
F129 & 1015 & --- & 66 & 4 & 72 & 2026-10-25 \\
F146 & 1028 & --- & 601 & 12 & 144 & 2026-11-28--11-29 \\
F146 & 1033 & $-127$ & 60 & 6 & 108 & 2026-10-30 \\
F146 & 1033 & $-120$ & 66 & 2 & 36 & 2026-10-14--10-18 \\
F146 & 1034 & --- & 66 & 3 & 54 & 2026-10-01--10-22 \\
F146 & 1042 & --- & 66 & 37 & 271 & 2026-10-24--12-06 \\
F158 & 1012 & $-127$ & 66 & 4 & 72 & 2026-10-30 \\
F158 & 1015 & --- & 66 & 4 & 72 & 2026-10-25 \\
F184 & 1012 & $-127$ & 66 & 4 & 72 & 2026-10-30 \\
F184 & 1042 & --- & 66 & 37 & 271 & 2026-10-24--12-06 \\
F184 & 1096 & --- & 60 & 246 & 2141 & 2026-11-28--11-29 \\
}
\newcommand{\fieldJName}{J269+65}
\newcommand{\progMain}{1012}

\newcommand{\progSecond}{1033}
\newcommand{\kNeighbor}{5}
\newcommand{\losWindow}{20}
\newcommand{\nRandom}{4,000}
\newcommand{\fofLink}{5}
\newcommand{\overdensThresh}{2}

\newcommand{\nOverdens}{98}

\newcommand{\overdensSentence}{The sample contains 98 such candidates with three or more members; the five richest, at $z=1.806, 1.229, 1.410, 1.436, 1.290$, have 35, 23, 19, 16, 16 members. The richest, at $z=1.806$, contains 35 galaxies within 16.9~cMpc.}

\newcommand{\volumeMpc}{\ensuremath{4.3\times10^{7}}}
\newcommand{\exampleMultiID}{364896}
\newcommand{\exampleMultiZ}{1.554}
\newcommand{\exampleMultiNlines}{8}
\newcommand{\exampleMultiLines}{H$\alpha$, [N\,\textsc{ii}], [S\,\textsc{ii}]\,$\lambda6718$, [S\,\textsc{ii}]\,$\lambda6733$, [O\,\textsc{iii}]\,$\lambda5008$, [O\,\textsc{iii}]\,$\lambda4960$, H$\beta$, H$\gamma$}

\newcommand{\exampleBroadID}{197310}
\newcommand{\exampleBroadZ}{1.637}
\newcommand{\exampleBroadFWHM}{3,220}
\newcommand{\exampleBroadMag}{19.9}

\newcommand{\nRefNirspec}{848}
\newcommand{\nRefDesi}{250}
\newcommand{\nRefDesiGal}{4,971}
\newcommand{\zTol}{0.02}

\newcommand{\nRobRefHa}{75}
\newcommand{\nRobOkHa}{73}
\newcommand{\nRobRefOIII}{29}
\newcommand{\nRobOkOIII}{29}
\newcommand{\nRobRefOII}{6}
\newcommand{\nRobOkOII}{6}
\newcommand{\nOIICandRef}{31}
\newcommand{\nOIICandOk}{17}

\newcommand{\rvTolNarrow}{0.005}
\newcommand{\rvTolWide}{0.02}

\newcommand{\rvAllN}{565}

\newcommand{\rvDzMedianAll}{\ensuremath{+8.9\times10^{-6}}}
\newcommand{\zaccTol}{0.005}
\newcommand{\zaccN}{557}
\newcommand{\zaccOk}{543}
\newcommand{\zaccFrac}{97\%}
\newcommand{\zaccCI}{97--98\%}
\newcommand{\zaccSigma}{0.0009}
\newcommand{\zaccSigmaKms}{269}
\newcommand{\zaccSigmaAbs}{0.0018}
\newcommand{\zaccSigmaMpc}{4.4}

\newcommand{\nLineRef}{701}
\newcommand{\purityLineAll}{51\%}
\newcommand{\nCleanRef}{207}
\newcommand{\purityClean}{70\%}

\newcommand{\nRefInband}{739}

\newcommand{\complInband}{14\%}
\newcommand{\nLineWrong}{345}
\newcommand{\nMisIDOIIIasHa}{14}

\newcommand{\nKinematic}{4,051}
\newcommand{\kinZLo}{0.6}
\newcommand{\kinZHi}{2.7}
\newcommand{\kinNHa}{3,201}
\newcommand{\kinNOIII}{505}
\newcommand{\kinReMedian}{0.45}

\newcommand{\kinSNRMin}{15}
\newcommand{\kinReMin}{0.32}
\newcommand{\kinContamMax}{0.5}
\newcommand{\kinNConfirmed}{3,500}

\newcommand{\fracInbandDetect}{50\%}

\newcommand{\nOrderZeroSCA}{17}
\newcommand{\contamResidFlight}{10--20\%}

\newcommand{\rollSepDeg}{7}

\newcommand{\lrdBetaOptMin}{0}
\newcommand{\lrdColorMin}{0.33}
\newcommand{\lrdBalmerDecMin}{8}

\newcommand{\zbestPurity}{57\%}
\newcommand{\zbestCompl}{53\%}

\newcommand{\gradeAPurity}{96\%}
\newcommand{\gradeACompl}{27\%}
\newcommand{\gradeABPurity}{91\%}
\newcommand{\gradeABCompl}{31\%}

\newcommand{\nZbestCalib}{556}

\newcommand{\pCalNine}{0.28}

\newcommand{\zbestRequireSnr}{10}
\newcommand{\nZbest}{182,332}

\newcommand{\nZbestRequired}{4,307}
\newcommand{\nZbestFallback}{58,411}

\newcommand{\nCBETierOneAll}{76}

\newcommand{\cbeZLo}{1.0}

\newcommand{\nCBEBroadBalmer}{187}

\newcommand{\zOxyLo}{1.76}
\newcommand{\zOxyHi}{2.77}

\newcommand{\nOxyStack}{1,365}

\newcommand{\oxyStackOThreeTwo}{\ensuremath{0.65\pm0.01}}

\newcommand{\haCountsMedRhoFlux}{1.2}
\newcommand{\haCountsMedRhoAll}{17,000}
\newcommand{\haCountsMedRhoRob}{5,700}
\newcommand{\haCountsMedRhoAllPozA}{1.4}

\newcommand{\haCountsMedRhoRobPozC}{0.8}
\newcommand{\cntSystHaEuclidRob}{$^{+42\%}_{-26\%}$}
\newcommand{\cntSystHaEuclidAll}{$^{+68\%}_{-6\%}$}
\newcommand{\cntSystHaLowRob}{$^{+53\%}_{-32\%}$}
\newcommand{\cntSystHaLowAll}{$^{+65\%}_{-6\%}$}
\newcommand{\cntSystOIIIRob}{$^{+9\%}_{-18\%}$}
\newcommand{\cntSystOIIIAll}{$^{+6\%}_{-21\%}$}

\newcommand{\lfVarFFiftyLo}{0.87}
\newcommand{\lfVarFFiftyHi}{1.15}

\newcommand{\lfVarCmaxRule}{c_{\rm max}/\sqrt{f}}
\newcommand{\fluxScaleVarPct}{3.6}
\newcommand{\lfVarPurLo}{16}
\newcommand{\lfVarPurHi}{84}
\newcommand{\covGrismMaxKs}{20.9}

\newcommand{\covAreaFZeroEightSeven}{0.95}

\newcommand{\lineLimFiveSigMain}{4.0}
\newcommand{\texpMainKs}{9.1}

\newcommand{\depthAlpha}{0.57}

\newcommand{\lineLimAtMediumPred}{11.0}

\newcommand{\lineLimMediumHlwas}{15}
\newcommand{\tGrismMediumKs}{1.5}

\newcommand{\lineLimAtDeepPred}{2.9}

\newcommand{\lineLimDeepHlwas}{5.8}
\newcommand{\tGrismDeepKs}{15.2}

\newcommand{\snrMediumHere}{19}

\newcommand{\pullSecondMain}{1.6}

\newcommand{\imgDepthFOneZeroSix}{25.2}
\newcommand{\imgTexpFOneZeroSix}{66}

\newcommand{\imgDepthFOneFourSix}{27.3}

\newcommand{\imgDepthFOneFiveEight}{25.1}

\newcommand{\imgDepthFOneEightFour}{24.5}

\newcommand{\desiNNz}{2{,}237}
\newcommand{\desiRomNNz}{5{,}352}
\newcommand{\desiNzBin}{0.01}
\newcommand{\desiNzZLo}{0.6}
\newcommand{\desiNzZHi}{1.6}
\newcommand{\desiNzSmooth}{0.05}
\newcommand{\desiNzR}{0.76}

\newcommand{\desiNzSig}{7.2}

\newcommand{\desiGapZLo}{0.98}
\newcommand{\desiGapZHi}{0.99}

\newcommand{\desiZoneZLo}{1.00}
\newcommand{\desiZoneZHi}{1.03}

\newcommand{\desiNZone}{124}
\newcommand{\desiExpZone}{87}

\newcommand{\envEdge}{1}

\newcommand{\xiN}{839}

\newcommand{\xiSnrRobust}{5}
\newcommand{\xiMismatchDex}{0.3}
\newcommand{\xiBetaLmax}{3200}
\newcommand{\xiNBetaPos}{14}
\newcommand{\xiZMed}{1.41}
\newcommand{\xiLamLo}{1389}
\newcommand{\xiLamHi}{1669}
\newcommand{\xiUDepth}{24.4}

\newcommand{\xiMedNoDust}{25.43}
\newcommand{\xiMedCalz}{25.24}

\newcommand{\eucMatchArcsec}{0.4}
\newcommand{\eucNRoman}{3,945}
\newcommand{\eucNMatch}{1,563}
\newcommand{\eucNGood}{12}
\newcommand{\eucAgreePct}{83}
\newcommand{\eucDzMed}{0.0000}
\newcommand{\eucDzNmad}{0.0006}
\newcommand{\eucNFlux}{9}
\newcommand{\eucFluxRatioMF}{0.86}
\newcommand{\eucFluxRatioMFErr}{0.09}
\newcommand{\eucFluxRatioOneD}{0.87}
\newcommand{\eucFluxRatioOneDErr}{0.09}

\newcommand{\exampleOIIIID}{352046}
\newcommand{\exampleOIIIZ}{1.991}

\newcommand{\exampleHzID}{402877}
\newcommand{\exampleHzZ}{2.546}

\newcommand{\exampleHzLines}{[O\,\textsc{iii}]\,$\lambda5008$, [O\,\textsc{iii}]\,$\lambda4960$, H$\beta$, [O\,\textsc{ii}]}

\newcommand{\fluxFlightNClean}{2,061}

\newcommand{\fluxFlightPointRatio}{1.04}
\newcommand{\fluxFlightPointScatter}{0.18}
\newcommand{\fluxFlightExtRatio}{1.02}

\newcommand{\fluxFlightApSmall}{1.1}

\newcommand{\fluxFlightPointLo}{0.89}
\newcommand{\fluxFlightPointHi}{1.28}

\newcommand{\fovNFieldSmall}{134}

\newcommand{\fovSideSmall}{7.8}
\newcommand{\fovSideMid}{16}
\newcommand{\fovSideLarge}{31}
\newcommand{\fovStayOneSmallP}{70}

\newcommand{\fovStayThreeSmallP}{47}
\newcommand{\fovFlipThreeSmallP}{19}

\newcommand{\fovStayThreeLargeP}{73}

\newcommand{\fovStayThreeSmallE}{43}

\newcommand{\fovStayThreeLargeE}{73}

\newcommand{\igmTierMedArea}{2,415}

\newcommand{\igmTierDeepArea}{19.2}

\newcommand{\imgPixScale}{0.1075}
\newcommand{\detThreshSigma}{3}
\newcommand{\detMinArea}{5}
\newcommand{\detKernelFwhm}{1.5}
\newcommand{\deblendNthresh}{32}
\newcommand{\deblendCont}{0.0003}
\newcommand{\confirmSnr}{5}
\newcommand{\rApForced}{0.32}
\newcommand{\rTotForced}{3.2}
\newcommand{\apcorLo}{1.22}
\newcommand{\apcorHi}{1.41}
\newcommand{\eucYOffForced}{0.04}
\newcommand{\eucJHOffForced}{0.01}
\newcommand{\eucHOffForced}{0.07}
\newcommand{\eucYNmadForced}{0.08}
\newcommand{\eucJHNmadForced}{0.06}
\newcommand{\eucHNmadForced}{0.05}

\newcommand{\kronPointLossLo}{0.10}
\newcommand{\kronPointLossHi}{0.15}
\newcommand{\astromEucNmadMas}{13}
\newcommand{\astromRmsMas}{9}
\newcommand{\nGaiaMatchMed}{90}
\newcommand{\areaImgWide}{0.94}
\newcommand{\areaImgFOneFourSix}{0.38}

\newcommand{\nNIRSpecLSS}{3,679}

\newcommand{\kinKmsPerPixLo}{180}
\newcommand{\kinKmsPerPixHi}{290}
\newcommand{\farCandN}{7}
\newcommand{\farCandTopN}{35}
\newcommand{\farCandTopZ}{1.806}

\newcommand{\lssZoneLo}{1.00}
\newcommand{\lssZoneHi}{1.03}
\newcommand{\nLSSZone}{606}
\newcommand{\nLSSZoneExp}{461}

\newcommand{\lssZoneSpanArcmin}{69}
\newcommand{\lssZoneSpanMpc}{69}

\newcommand{\nirspecSpikeLoZ}{0.75}

\newcommand{\nirspecSpikeZoneZ}{1.02}
\newcommand{\nirspecSpikeZoneN}{29}
\newcommand{\nirspecSpikeZoneExp}{21}

\newcommand{\nirspecSpikeHiZ}{1.23}

\newcommand{\nirspecSpikeFarZ}{1.81}
\newcommand{\nirspecSpikeFarN}{130}
\newcommand{\nirspecSpikeFarExp}{48}
\newcommand{\romanSpikeFarN}{428}
\newcommand{\romanSpikeFarExp}{265}

\newcommand{\lssZoneLamLo}{1.313}
\newcommand{\lssZoneLamHi}{1.333}

\newcommand{\kinExOneID}{260540}
\newcommand{\kinExOneZ}{0.680}
\newcommand{\kinExOneRe}{0.42}

\newcommand{\kinRotAmp}{380}
\newcommand{\kinRotMorphAmp}{40}
\newcommand{\kinRotAmpRaw}{450}
\newcommand{\kinRotMorphMin}{-10}
\newcommand{\kinRotMorphMax}{190}
\newcommand{\kinRotExtent}{0.44}
\newcommand{\kinRotNcol}{9}
\newcommand{\kinRotSNRMin}{5}

\newcommand{\klN}{3,706}

\newcommand{\klSNRRef}{20}

\newcommand{\klDensMedAm}{0.07}
\newcommand{\klTotMed}{\ensuremath{6.5\times10^{5}}}

\newcommand{\klDensDeepAm}{0.7}
\newcommand{\klTotDeep}{48,000}

\newcommand{\klTexpMedKs}{8.1}

\newcommand{\lfArea}{1.04}
\newcommand{\lfAreaDeep}{0.42}

\newcommand{\lfFlimCAllDeep}{0.8}
\newcommand{\lfFlimCSolidAllDeep}{1.3}
\newcommand{\lfFlimCAllOuter}{1.7}

\newcommand{\lfFlimCRobDeep}{1.1}
\newcommand{\lfFlimCSolidRobDeep}{1.5}
\newcommand{\lfFlimCRobOuter}{1.8}

\newcommand{\lfCntCmin}{0.5}
\newcommand{\lfCntCsolid}{0.8}
\newcommand{\oiiiCntCVLo}{5}
\newcommand{\oiiiCntCVHi}{7}
\newcommand{\haAllBrightN}{638}

\newcommand{\haAllBrightRob}{11}
\newcommand{\lfNHa}{33,377}
\newcommand{\lfNHaRob}{5,264}

\newcommand{\lfKRob}{6.7}

\newcommand{\hlwasFluxMedium}{\ensuremath{1.5\times10^{-16}}}
\newcommand{\hlwasFluxDeep}{\ensuremath{5.8\times10^{-17}}}
\newcommand{\litBagleyHaCorr}{3,266}

\newcommand{\litBagleyOIIICorr}{445}
\newcommand{\lfFluxScale}{0.97}
\newcommand{\lfNIIfac}{0.71}
\newcommand{\lfZHaLo}{0.59}
\newcommand{\lfZHaHi}{1.86}

\newcommand{\haCountsMediumEuclidRob}{2,900}
\newcommand{\haCountsMediumEuclidRobErr}{290}

\newcommand{\haCountsMediumEuclidAll}{10,000}
\newcommand{\haCountsMediumEuclidAllErr}{880}

\newcommand{\haCountsMediumEuclidPozA}{12,000}

\newcommand{\haCountsMediumEuclidPozC}{6,900}

\newcommand{\haCountsMediumLowRob}{3,000}

\newcommand{\haCountsMediumLowAll}{4,800}

\newcommand{\haCountsMediumLowPozA}{7,500}

\newcommand{\haCountsMediumLowPozC}{4,500}
\newcommand{\haCountsDeepEuclidRob}{4,200}

\newcommand{\haCountsDeepEuclidAll}{17,000}

\newcommand{\haCountsDeepEuclidPozA}{37,000}

\newcommand{\haCountsDeepEuclidPozC}{25,000}

\newcommand{\haCountsDeepLowRob}{1,600}

\newcommand{\haCountsDeepLowAll}{6,200}

\newcommand{\haCountsDeepLowPozA}{17,000}

\newcommand{\haCountsDeepLowPozC}{12,000}

\newcommand{\lfNBright}{1,903}

\newcommand{\lfBrightRob}{107}
\newcommand{\litZhaiTwoLo}{1,400}
\newcommand{\litZhaiTwoHi}{2,164}

\newcommand{\litZhaiZLo}{1.0}
\newcommand{\litZhaiZHi}{1.9}
\newcommand{\haCmpBagleyRob}{2,100}
\newcommand{\haCmpBagleyAll}{11,000}

\newcommand{\haCmpZhaiRob}{720}
\newcommand{\haCmpZhaiAll}{7,500}

\newcommand{\haAllRobRatioMedium}{3.6}

\newcommand{\haCountsMedPozCRatio}{1.5}
\newcommand{\haCountsMedPozARatio}{0.9}

\newcommand{\oiiiNAll}{11,310}

\newcommand{\oiiiNRob}{3,176}

\newcommand{\oiiiCntRob}{600}

\newcommand{\oiiiCntAll}{1,500}

\newcommand{\oiiiCountsMediumRob}{1,200}
\newcommand{\oiiiCountsMediumAll}{2,500}
\newcommand{\oiiiCountsDeepRob}{5,000}
\newcommand{\oiiiCountsDeepAll}{8,500}

\newcommand{\cbeLFZHi}{1.86}

\newcommand{\cbeLFNBefore}{57}

\newcommand{\cbeLFNVeto}{30}

\newcommand{\cbeLFNgtFourTwoBeforeN}{22}
\newcommand{\cbeLFLogLCut}{43}

\newcommand{\cbeLFNgtLRDN}{2}

\newcommand{\lfInjNHa}{1,009}
\newcommand{\lfInjNOIII}{1,012}
\newcommand{\lfRhoHa}{0.78}
\newcommand{\lfRhoOIII}{0.80}
\newcommand{\lfPurHaAllRef}{1,028 of 1,478}
\newcommand{\lfPurHaAllMean}{81\%}
\newcommand{\lfPurHaRobRef}{463 of 478}
\newcommand{\lfPurHaRobMean}{98\%}

\newcommand{\lfPurOIIIAllMean}{89\%}

\newcommand{\lfPurOIIIRobMean}{99\%}
\newcommand{\lfPurHaAllBright}{29\%}

\newcommand{\lfCMaxAll}{68\%}

\newcommand{\lfCMaxRob}{49\%}
\newcommand{\lfExpHaN}{1,028}
\newcommand{\lfExpHaLo}{88\%}
\newcommand{\lfExpHaHi}{91\%}

\newcommand{\expSysFrac}{15\%}
\newcommand{\lfHostSNR}{10}
\newcommand{\lfHostMlim}{25.0}
\newcommand{\lfHostWHa}{1.0}

\newcommand{\lfHostPTwentyTwo}{100\%}
\newcommand{\lfHostPTwentyThree}{99\%}

\newcommand{\lfCAlphaHa}{1.0}
\newcommand{\lfCFFiftyHa}{0.5}
\newcommand{\lmapN}{6}
\newcommand{\lmapIDs}{151798, 289733, 362373, 385168, 364896, 260540}
\newcommand{\lmapZMin}{0.68}
\newcommand{\lmapZMax}{1.55}

\newcommand{\lmapNexpMin}{27}
\newcommand{\lmapNexpMax}{67}
\newcommand{\lmapNexpSecond}{4}
\newcommand{\lmapCorrMin}{0.59}
\newcommand{\lmapCorrMax}{0.90}

\newcommand{\lmapField}{2.6}

\newcommand{\mapSigmaPerp}{5}
\newcommand{\mapSigmaLos}{8}
\newcommand{\mapSigmaRef}{150}
\newcommand{\mapSliceHalf}{15}
\newcommand{\mapSliceDvCand}{1000}

\newcommand{\mapZLo}{0.55}
\newcommand{\mapZHi}{2.0}
\newcommand{\mapNCone}{7,006}

\newcommand{\mapNCandShown}{42}
\newcommand{\mapCandMinShow}{5}

\newcommand{\mapSliceZ}{0.695, 1.015 and 1.806}

\newcommand{\mapSliceNCand}{1, 1 and 6}
\newcommand{\mapSliceNMem}{5, 5 and 57}

\newcommand{\nExpGrismTotal}{78}

\newcommand{\tGrismTotalHr}{5.8}
\newcommand{\tImgTotalS}{1{,}290}
\newcommand{\obsDateFirst}{2026-10-14}
\newcommand{\obsDateLast}{2026-10-30}

\newcommand{\progImgExtra}{1015, 1028, 1034, 1042 and 1096}
\newcommand{\tImgExtraKs}{30}

\newcommand{\obsDateFirstAll}{2026-10-01}
\newcommand{\obsDateLastAll}{2026-12-06}

\newcommand{\ontraceMaxDy}{1.2}
\newcommand{\orderTwoRatio}{1.5\%}

\newcommand{\pzNEuclidPct}{74}
\newcommand{\qsoN}{86}

\newcommand{\qsoDlogGal}{+0.09}
\newcommand{\qsoDlogGalErr}{0.04}

\newcommand{\qsoNSpike}{14}
\newcommand{\qsoNSpikeExp}{5.0}
\newcommand{\qsoSpikeZLo}{1.40}
\newcommand{\qsoSpikeZHi}{1.44}

\newcommand{\lineLimAtMediumPredScaled}{17.6}
\newcommand{\lineLimAtDeepPredScaled}{4.6}

\newcommand{\densRhoResidMax}{0.11}

\newcommand{\lfBrightFWHMFrac}{77\%}
\newcommand{\lfBrightContamFrac}{49\%}

\newcommand{\injRhoHaCompact}{0.66}

\newcommand{\injRhoOCompact}{0.77}
\newcommand{\injRhoOExt}{0.71}
\newcommand{\rgbScaleArcmin}{10}

\newcommand{\rgbScaNum}{16}
\newcommand{\rgbScaExp}{298}

\newcommand{\trNPerm}{1,000}
\newcommand{\pzNVal}{5,815}
\newcommand{\pzSigma}{0.035}
\newcommand{\pzOutPct}{7}
\newcommand{\pzNValCommon}{5,745}
\newcommand{\pzSigmaOld}{0.076}
\newcommand{\pzOutPctOld}{18}

\newcommand{\pzNTracer}{113,525}
\newcommand{\pzNTarget}{49,387}
\newcommand{\pzFqPct}{11}
\newcommand{\pzLosSmear}{170}

\newcommand{\pzRhoMapLo}{0.09}
\newcommand{\pzRhoMapHi}{0.11}
\newcommand{\trNSet}{24}

\newcommand{\fqMaxAbs}{3.6}

\newcommand{\sfrEmWOne}{$-$3.4}
\newcommand{\sfrEmWThree}{$-$0.2}
\newcommand{\sfrEmWEight}{+2.5}
\newcommand{\sfrPzWOne}{$-$0.9}
\newcommand{\xiObsMaxAbs}{1.0}
\newcommand{\pzSpreadRatioLo}{20}
\newcommand{\pzSpreadRatioHi}{30}

\newcommand{\valFigNPEight}{989}

\newcommand{\valFigPEightOut}{49}
\newcommand{\valFigRobustOut}{20}

\newcommand{\walkID}{238775}
\newcommand{\walkZ}{1.611}
\newcommand{\walkMag}{22.6}
\newcommand{\walkNExp}{54}
\newcommand{\walkSCA}{7}

\newcommand{\drVersion}{v1.0p}
\newcommand{\pipeVersion}{1.0}
\newcommand{\fluxCalPct}{16}

\newcommand{\fluxCalErrCal}{2}
\newcommand{\fluxCalErrEpoch}{3}
\newcommand{\fluxCalEpoch}{2026 November~8}

\newcommand{\romancalVersion}{1.2.0}
\newcommand{\crdsContext}{roman\_0104}

\newcommand{\fqPzWTwoFiftyOne}{2.4}